\documentclass[twocolumn,trackchanges]{aastex701}

\usepackage{booktabs}
\usepackage{amsmath,amssymb}
\usepackage{placeins}
\newcommand{\msun}{\ensuremath{M_\odot}}
\newcommand{\rsun}{\ensuremath{R_\odot}}
\newcommand{\lsun}{\ensuremath{L_\odot}}
\newcommand{\kms}{\ensuremath{\mathrm{km\,s^{-1}}}}
\newcommand{\gstar}{Gaia DR4~5880159842877908352}
\newcommand{\cfref}[1]{Figure~\ref{#1}}
\shorttitle{A Mass-Gap Black Hole Candidate in Gaia DR4}
\shortauthors{Li}
\newcommand{\authorinfo}{%
\author[gname={Zhuofu (Chester)},sname=Li]{Zhuofu (Chester) Li}
\affiliation{DiRAC Institute and the Department of Astronomy, University of Washington, 3910 15th Ave NE, Seattle, WA, 98195, U.S.A.}
\email[show]{zhuofu@uw.edu}}

\begin{document}
\hypersetup{pdfauthor={Zhuofu (Chester) Li},pdftitle={A Mass-Gap Black Hole Candidate in a 63-Day Binary Identified with Gaia DR4}}
\setcounter{dbltopnumber}{2}
\renewcommand{\dbltopfraction}{0.96}
\renewcommand{\dblfloatpagefraction}{0.97}
\renewcommand{\textfraction}{0.04}
\title{A Mass-Gap Black Hole Candidate in a 63-Day Binary Identified with Gaia DR4}
\authorinfo
\begin{abstract}
We identify \gstar{} as a candidate mass-gap black hole binary in an independent search of Gaia Data Release 4 epoch astrometry. The astrometric orbit recovers the 63.3-day spectroscopic period. The optical light curves show two maxima per orbit near the radial velocity extrema, as expected for ellipsoidal variability. The joint astrometric and radial velocity mass function is $2.97$ [2.57, 3.40]\msun{}. Modeling the light curves and fluxes with a tidally distorted giant and a dark companion gives masses of $0.68^{+0.21}_{-0.15}$ and $4.62^{+0.63}_{-0.56}$\,\msun{}, respectively. 
Among the eight reference models, a dark companion provides the best fit. The inferred companion mass is robust across the tested calibrations, although the relative Bayesian evidence for a dark companion versus a rapidly rotating stellar pair is sensitive to calibration and prior assumptions.
If the companion is a single dark object, its inferred mass favors a black hole over a neutron star. However, a pair of rapidly rotating stars with a combined mass of \(4.57\)\msun{} remains a viable alternative. Phase-resolved blue-optical spectroscopy is needed to distinguish between these scenarios.
\end{abstract}
\keywords{\uat{Astrometric binary stars}{79} --- \uat{Spectroscopic binary stars}{1557} --- \uat{Ellipsoidal variable stars}{455} --- \uat{Stellar mass black holes}{1611}}

\section{Introduction}\label{sec:intro}

The masses of neutron stars and stellar-mass black holes encode how stellar cores collapse and how they exchange mass with their companions. Dynamical measurements in X-ray binaries motivated a proposed lower mass gap, approximately $2.5$--$5\,\msun{}$, between the heaviest neutron stars and the least massive black holes \citep{Ozel2010MassGap,Farr2011MassGap}. The boundaries of this interval depend on the population and on how the masses are inferred. The maximum neutron-star mass also depends on the equation of state and rotation \citep{Margalit2017MaxMass,Romani2022J0952}. The gravitational-wave event GW230529 provides evidence for a compact object in this range \citep{LVK2024GW230529}. Dynamical measurements of low-mass black holes in detached binaries would probe the remnant mass distribution in a population with different selection effects from those of merging and accreting systems.

In a detached binary, accretion may be too weak to produce detectable X-ray or radio emission. The gravitational pull of the companion can still be measured through the motion of the visible star. Radial velocities (RVs) give the spectroscopic mass function, which is a lower bound on the companion mass. A measured astrometric orbit then constrains the inclination, so the mass can be inferred for an assumed mass of the visible star. For an unresolved binary, the measured position is the photocenter. Light from a companion shifts this position relative to the visible star and must be included when interpreting the angular size of the orbit.

Gaia astrometry and spectroscopic follow-up established Gaia BH1, a $\simeq9.6\,\msun{}$ black hole with a Sun-like companion, and Gaia BH2, a $\simeq8.9\,\msun{}$ black hole with a red giant companion \citep{ElBadry2023BH1,ElBadry2023BH2}. Gaia BH3, discovered in pre-release astrometry, contains a black hole of about $33\,\msun{}$ and a metal-poor giant \citep{Gaia2024BH3}. The DR4 discovery paper reports 26 high-confidence systems, including those three, from astrometric, spectroscopic, and combined binary solutions \citep{Gaia2026BH}. Most of the orbits have periods of hundreds to thousands of days. The sample also includes a 1.88-day system and systems with evolved visible stars. The study's companion-mass criteria were designed to select a high-confidence sample and limit its sensitivity to the proposed lower mass gap.

The interpretation of an unseen mass requires particular care in binaries that have exchanged mass. A stripped giant can have the luminosity of a substantially more massive single star, so adopting a single-star mass may inflate the inferred companion mass. An accretor spun up by mass transfer can produce broad, shallow lines. Spectral disentangling revealed luminous companions in LB-1 and HR~6819, as well as in the candidate mass-gap systems known as the Unicorn and the Giraffe \citep{Shenar2020LB1,ElBadryQuataert2021BeStripped,Frost2022HR6819,ElBadry2022StrippedGiants}. In a hierarchical triple, two stars in the inner orbit divide the dynamical mass and can be much fainter than a single main-sequence star of the same total mass. Such a pair can escape detection in both spectra and astrometry \citep{ElBadry2022NGC2004,Nagarajan2024ESPRESSO}.

Here we investigate \gstar{} ($G=14.13$). OGLE previously identified it as an ellipsoidal variable with a 63.313-day period, and \citet{GarciaMoreno2026MassTransfer} listed it as a candidate mass-transferring binary \citep{Soszynski2026OGLE}. We identified it as a compact-object candidate in a search of the DR4 epoch astrometry. It is absent from the official DR4 black hole list, and we found no previous compact-object claim for the source. Its astrometry, RVs, and photometry establish a common orbital interpretation, and the large RV amplitude requires a massive companion. We use its spectrum, spectral energy distribution, and double-wave light curve to constrain the giant and test whether the companion could be a single black hole or a stellar system.

\section{Methods}\label{sec:discovery}

\subsection{Gaia DR4 sample and astrometric search}

We searched the Gaia DR4 non-single-star tables, including the supplementary solutions \citep{Gaia2026DR4Content,GaiaDR4Doc,Damerdji2026DR4SB1}. Of 5,938,714 solution records, 97,794 for 96,455 distinct sources passed a preliminary mass-function cut of $0.3\,\msun{}$ using catalog astrometry or spectroscopy. We first prioritized sources with well-measured large astrometric mass functions and some poorly constrained orbits with large median mass functions. The wider search also included sources selected through spectroscopy alone. We queried the bulk epoch astrometry first and used DataLink for prioritized sources outside those products. We filtered and combined the detector measurements into one along-scan position per accepted visit \citep{Hernandez2026DR4Astrometry}. The five subsets with final grades contain 89,880 targets, of which 89,280 had enough usable data for a search. The sixth subset of 6,575 sources had no final ranking in this analysis.

We searched periods of 1--10,000 days without supplying the catalog periods. We screened periods with sinusoids and their harmonics and fit Keplerian orbits near the leading periods and their submultiples. At fixed period, eccentricity, and phase, the projected orbital coefficients, position, proper motion, and parallax enter linearly. The orbit had to improve the Bayesian information criterion (BIC) by at least 43 relative to the best competing model, with at least 20 visits and 10 visibility periods. That threshold was set at the 99.99th percentile of 27,952 scrambled development time series. The competing models describe single-star motion, acceleration, and signals dependent on scan direction.

\subsection{Vetting and candidate selection}

We resampled visibility periods to evaluate whether the adopted solution survived changes in time coverage. A well-sampled period had to be recovered in at least 18 of 20 resamplings, with at least 80\% of the period support in the leading solution and at least half the improvement in $\chi^2$ retained when any one observing group was omitted. Image profile, astrometric noise, and variability diagnostics reduced the grade of susceptible systems. The highest grade, A+, required a robust orbit, a fifth-percentile astrometric mass function or lower companion mass statistic of at least $3\,\msun{}$, and an inferred median companion mass greater than twice the primary's catalog upper mass estimate. Additional flags and RV disagreement could lower this grade. In the absence of a confirming velocity orbit, $\Delta{\rm BIC}<100$ capped the grade at B. The RV checks used catalog solutions and individual Gaia Radial Velocity Spectrometer (RVS) visits where available. We compared orbital periods and tested the velocity amplitude implied by the astrometry \citep{Gaia2026BH}.

We matched the graded sources by Gaia identifier to published candidate lists. Of 70,999 detections, 3,279 received a candidate grade and 26 received A+. The target entered through its single-lined spectroscopic binary (SB1) solution. We identified its OGLE counterpart, matched public light curves, imaging and spectroscopy, and used these data for characterization outside the blind search. To assess its absence from the official DR4 sample, we applied that paper's criteria to the published source properties using the catalog values specified there. The official SB1 route used a different catalog mass estimate and required a companion-to-primary mass ratio greater than two. The source's catalog ratio of 1.56 failed that cut. Appendix~\ref{app:select} gives the selection replay. The physical inference uses the underlying measurements and does not use the grade as a likelihood term.

\section{Analysis}\label{sec:analysis}

\subsection{Photometric periods and phase curves}

We used Gaia $G$, $G_{\rm BP}$, and $G_{\rm RP}$ epoch photometry and ground-based OGLE $I$ photometry, supplemented by TESS, SkyMapper, and NEOWISE $W1$ and $W2$ \citep{Soszynski2026OGLE,Ricker2015TESS,Onken2024SkyMapper}. We removed invalid measurements, clipped Gaia photometric outliers against a harmonic model, and allowed for excess scatter. We used six-hour TESS bins, fit offsets and pointing terms by sector, and fit separate offsets for the SkyMapper filters and OGLE seasons. We used visit-averaged NEOWISE measurements. Appendix~\ref{app:phot} gives the additional cross-checks and describes why we use only Gaia and OGLE for the tidal fit.

For the survey-by-survey comparison, we search periods of 5--300 days and maximize the improvement in weighted $\chi^2$ from adding a sinusoid to each survey's nuisance model. We refine the period at the maximum and phase-fold the seven displayed light curves at their own peaks (\cfref{fig:phase}). The same search is applied to $W2$. The adopted periods describe the strongest photometric modulation on the searched interval. We use the sampling window and injections at the actual observing epochs to investigate aliases, and classify an orbital harmonic using the independent orbital measurements. For timing and for the physical inference we use the original timestamps, a common orbital ephemeris, and the covariant light-curve constraints. Phase relations between the brightness and RVs are evaluated on that common ephemeris.

\subsection{Stellar spectrum and spectral energy distribution}

We fit 15 Gaia XP flux bins with their covariance and 19 optical and infrared fluxes extending to $8\,\mu$m. The SED likelihood accounts for flux calibration within surveys, orbital phase, and smooth model discrepancies. We use ATLAS12 atmospheres and test photospheres with normal, intermediate, and depleted hydrogen abundances \citep{Kurucz2014}. In the reference case the surface hydrogen mass fraction is 0.19. We fit the temperature, extinction, and angular radius, using the parallax to infer the physical radius. We adopt a field-calibrated extinction law and compare another law and revised survey response curves \citep{Fitzpatrick2019,Green2025,Gordon2023Extinction}. Luminous components in the reference grid share a distance and foreground extinction. We test additional extinction and disk emission separately. The Gaia RVS spectra constrain the line profiles and possible secondary light. We search for weak moving lines by injecting companion spectra at the observed epochs (Appendix~\ref{app:star}).

\subsection{Orbit and tidal response}

We fit the projected photocenter orbit to the along-scan positions and use the RVs to constrain the line-of-sight motion. We correct the astrometric zero point and test alternative detector averaging and color corrections (Appendices~\ref{sec:methods} and \ref{app:orbit}). Given RV semiamplitude $K_1$, eccentricity $e$, period $P$, inclination $i$, and visible-star mass $M_1$, the total outer companion mass $M_2$ obeys
\begin{equation}
 f=\frac{P K_1^3(1-e^2)^{3/2}}{2\pi G_{\rm N}}
  =\frac{M_2^3\sin^3 i}{(M_1+M_2)^2},
 \label{eq:mass}
\end{equation}
where $G_{\rm N}$ is the gravitational constant. A luminous companion both shifts the photocenter and dilutes the ellipsoidal modulation. We apply the same predicted light fractions to both effects.

The distorted giant's light curve constrains its mean density. To lowest order, the second-harmonic amplitude scales as $(M_2/M_1)(R_1/a)^3\sin^2 i$, where $R_1$ is the giant's radius and $a$ the relative semimajor axis \citep{MorrisNaftilan1993Ellipsoidal}. At a fixed orbital period and inclination, this is approximately proportional to $R_1^3/M_1$ when $M_2\gg M_1$. We integrate the intensity over the distorted surface with limb and gravity darkening, irradiation, Doppler beaming, and dilution. We assume an aligned spin and allow the rotation period to vary. We express the filling factor using the volume-equivalent Roche-lobe radius and check the calculated harmonics against PHOEBE \citep{Eggleton1983Roche,Prsa2016PHOEBE,Conroy2020PHOEBE}.

\begin{figure*}[!t]
\centering
\includegraphics[width=\textwidth]{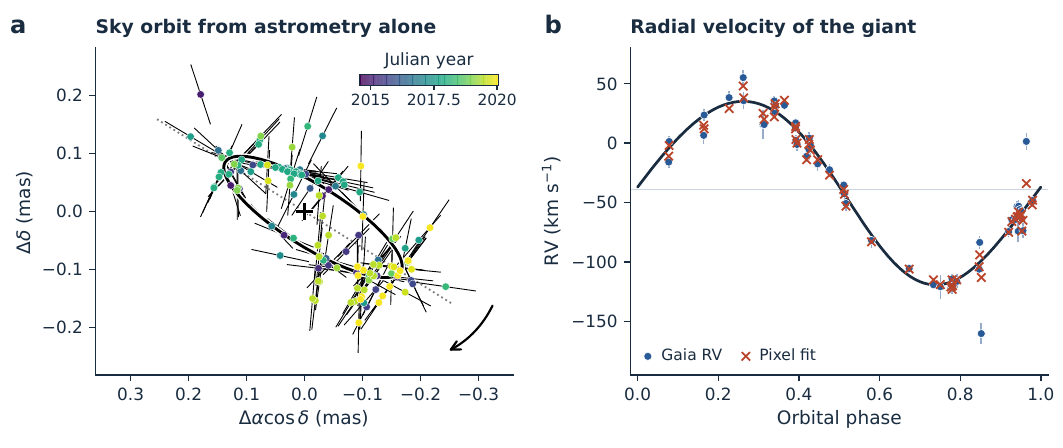}
\caption{\textbf{Astrometric and spectroscopic orbits of \gstar{}.}
\textbf{(a)} Sky orbit fitted to 127 Gaia visits using astrometry alone. The model supplies the position perpendicular to each Gaia scan. The bars show the $1\sigma$ uncertainty along each scan, and the colors indicate the observing epochs. The cross marks the barycenter, the dotted line the line of nodes, and the arrow the direction of motion.
\textbf{(b)} The 52 Gaia radial velocities (RVs) folded on the joint orbit, with $1\sigma$ measurement errors and the fitted RV curve. Crosses show our independent velocity extraction from the same spectra. Phase zero is BJD(TCB) 2457933.462.}
\label{fig:orbit}
\end{figure*}

\begin{figure*}[!t]
\centering
\includegraphics[width=\textwidth]{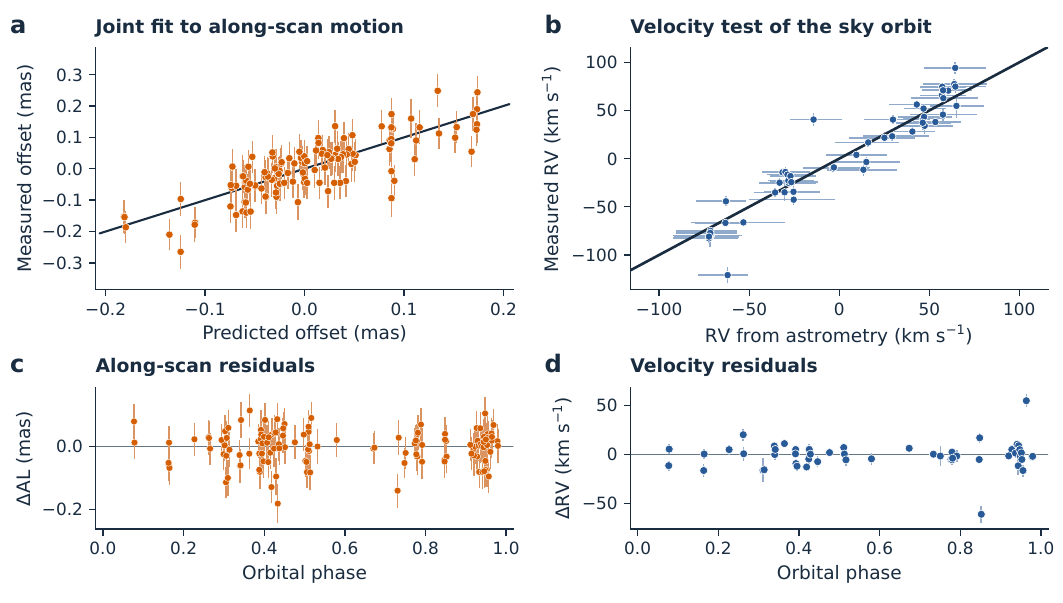}
\caption{\textbf{Orbital consistency checks for \gstar{}.}
\textbf{(a)} Measured along-scan offsets after subtracting position, proper motion, parallax, and color terms, compared with the predictions of the joint astrometric and RV fit.
\textbf{(b)} The 52 Gaia RVs compared with velocities predicted from the astrometry-only orbit assuming negligible companion light. Measurements and predictions have each been centered by their weighted means. The horizontal bars enclose the central 90\% of the predicted velocities.
\textbf{(c, d)} Joint-fit residuals in along-scan offset and RV. Vertical error bars in all panels show $1\sigma$ measurement uncertainties.}
\label{fig:orbitchecks}
\end{figure*}

\subsection{Companion models and statistical inference}

We compare eight reference models. One assigns zero light to the outer companion. Three place the mass in one main-sequence star with moderate rotation, rapid rotation, or equator-on viewing at 99.9\% of critical rotation. Three split it between two stars with equal masses, unequal masses, or rapid rotation. The eighth adds an optically dark $1.4\,\msun{}$ remnant to a luminous star. We use MIST and Geneva tracks and compute directional fluxes for gravity-darkened stars \citep{Choi2016MIST,Georgy2013,EspinosaLaraRieutord2011GravityDarkening}. For an inner binary we model the outer motion using its total mass and include the light of both stars. We also check spectra, inner-orbit perturbations, and the evolution and survival of representative triples (Appendices~\ref{app:star} and \ref{app:evol}).

The joint likelihood combines Student's $t$ RV errors, Gaussian along-scan errors with extra scatter, the mean fluxes, and the period and 24 light-curve coefficients with their covariance. A separate analysis substitutes the spectral pixels for the RVs. We use uniform priors on $P$, $\cos i$, and $e$ within 62--65 days, $-0.65$--0.65, and 0--0.2, respectively, and log-uniform priors on $M_1$ and $R_1$ over 0.2--4.5\,\msun{} and 10--34\,\rsun{}. We sample four independent ensembles per model, assess convergence with split statistics and longer runs, and use bridge sampling to compare integrated likelihoods \citep{terBraak2006,Meng1996,Gronau2017}. We quote posterior medians and central 90\% credible intervals unless otherwise stated. The fits retain the dependence between parallax and the physical radius, between radius and the tidal mass, and between inclination and the mass inferred from the mass function. We test sensitivity to the extinction law, stellar composition, assumed rotation, noise correlations, and calibration. Appendix~\ref{app:models} describes the model priors, predictive checks, and evidence estimators.

\section{Results}\label{sec:results}

\subsection{Astrometric orbit and independent period measurements}

The blind astrometric search recovers a 63.304865-day orbit in 127 Gaia visits drawn from 42 visibility periods. It lowers the BIC by 57.34, 56.69, and 63.05 relative to the single-star, acceleration, and scan-angle models, respectively. All 20 discovery resamples recover this period and the least favorable group deletion retains 84\% of the improvement in $\chi^2$. The discovery estimate combines an astrometric mass-function fifth percentile of $1.786\,\msun{}$ with a catalog lower estimate of $0.900\,\msun{}$ for the giant. The resulting companion statistic of $3.013\,\msun{}$ exceeds the A+ mass threshold by only $0.013\,\msun{}$. This selection estimate precedes the physical fits in Table~\ref{tab:main}. Adopting $0.68\,\msun{}$ as the lower input would reduce the statistic to $2.77\,\msun{}$ and the grade to B (Appendix~\ref{app:select}).

In our characterization, the field-corrected astrometry-only fit around the 63-day peak gives $P=63.408$ [63.253, 63.577] days, $a_0=0.175$ [0.149, 0.202] mas, and $i=106.7^\circ$ [$99.0^\circ$, $114.2^\circ$]. The astrometric orbit and its predicted velocities are shown in \cfref{fig:orbit}a and \cfref{fig:orbitchecks}b. If the companion is dark, that fit predicts $K_1=71.7$ [61.2, 84.0]\,\kms{}. The measured RV semiamplitude falls within this range. The astrometric prediction depends on the photocenter tracing the giant, a premise examined below.

The 43 measurements used by the Gaia SB1 pipeline reproduce the catalog value of 63.29995 days, with $\chi^2=138.65$ for 37 degrees of freedom. The RV-only fit to all 54 visits gives $P=63.289$ [63.242, 63.336] days, $K_1=77.2$ [73.5, 80.8]\,\kms{}, and $f=3.01$ [2.59, 3.44]\,\msun{}. These fits use the RVS rather than the along-scan positions. Independent of Gaia, the OGLE $I$ data cover 4,128 days and give a dominant modulation period of 31.660 days. The joint clock from Gaia and OGLE photometry is $P=63.3186$ [63.3084, 63.3286] days when the modulation is interpreted as the second orbital harmonic. All three measurement types thus support a physical orbit near 63.3 days. The RV fit at Gaia's nominal 62.97-day precession period incurs an increase of 43.5 in $-2\ln\mathcal{L}$ \citep{Holl2023ScanAngle,GaiaDR4Doc}.

\begin{figure*}[!t]
\centering
\includegraphics[width=0.96\textwidth]{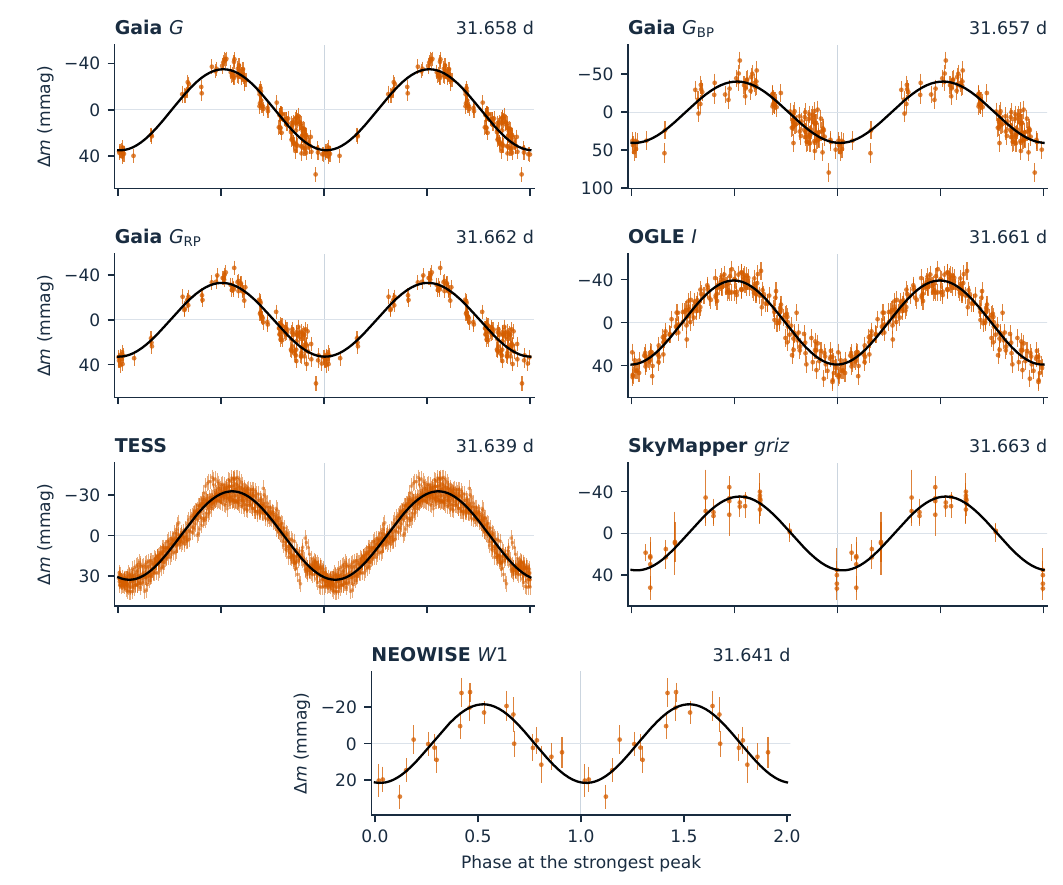}
\caption{\textbf{Light curves folded at the strongest photometric period in each series.}
The title of each panel gives the survey or passband and the period at the maximum of its 5--300-day single-sinusoid search. Two cycles are shown from a common reference epoch. The solid curve shows the fitted sinusoid after removing the fitted photometric offsets and, for TESS, the centroid terms. SkyMapper combines the four filters with separate zero points. Seven series peak near 31.66 days, close to half the orbital period inferred from radial velocities and astrometry.}
\label{fig:phase}
\end{figure*}

\subsection{Photometric modulation and sampling aliases}

Seven of the eight photometric series peak between 31.639 and 31.663 days in the survey-by-survey search. The Gaia optical bands and OGLE $I$ agree to within 0.005 days. The refined OGLE peak is 31.6614 [31.6569, 31.6658] days, from a local 90\% likelihood profile conditional on the adopted weights and seasonal offsets. Doubling this result gives 63.3227 [63.3138, 63.3316] days. These estimates use the display reductions. The separate timing fit above uses alternative masks and accounts for correlated noise. TESS peaks at 31.6394 days, but at the common half-period its power is still 99.2\% of the maximum. Its formal local profile favors the displaced peak. Changing the small-aperture fit to sector offsets alone moves the local maximum to 31.6806 days. The archived larger-aperture reduction gives 31.6601 [31.6537, 31.6665] days. These changes demonstrate sensitivity to preprocessing and leave the individual contributions of crowding, background, and pointing unresolved. The sparse SkyMapper and $W1$ series have secondary peaks with 98.1\% and 97.2\% of their respective maxima. Different visit cadences, time baselines, and photometric weights affect how well the periods and their aliases are separated.

The strongest $W2$ peak occurs at 145.350 days. At the optical harmonic (31.6596 days) the power is 93.1\% of this maximum, and the separated 8.6895-day peak reaches 98.1\%. The 21 visit means span 3,648 days with gaps of about five to seven months. The normalized window power at the frequency separation is 0.64. Sampling a noiseless 31.6596-day signal at these epochs produces a peak near 145.35 days with 90.6\% of the power at the input period. In 8,192 illustrative white-noise injections, 24.2\% place the global maximum within half an inverse baseline of the input frequency and 7.8\% place it within that tolerance of the 145-day alias. The result shows how the $W2$ sampling can produce a competing peak. The fractions are conditional on the injected signal and noise and do not identify the cause of the observed peak uniquely.

\begin{figure*}[!t]
\centering
\includegraphics[width=0.98\textwidth]{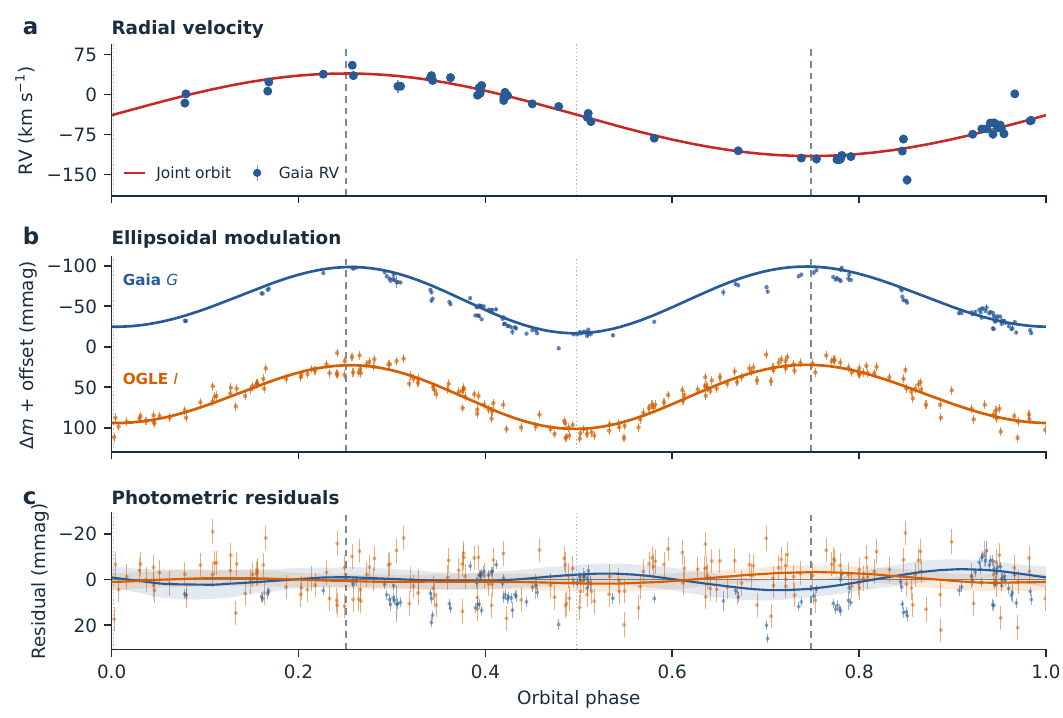}
\caption{\textbf{Radial velocities and tidal modulation over one orbit of \gstar{}.}
We fold all observations at $P=63.31730$ days about BJD(TCB) 2457933.46158, the phase origin used in \cfref{fig:orbit}b to the precision shown there. Dashed lines indicate maximum and minimum RV at phases 0.251 and 0.748. Dotted lines mark the conjunctions, close to phases 0 and 0.5.
\textbf{(a)} Individual Gaia RVs with formal errors and the RV curve from the best joint fit including the photometric clock. 
\textbf{(b)} Gaia $G$ and OGLE $I$ photometry and the physical tidal curves from that same solution, with display offsets of $-60$ and $+60$ mmag, respectively. Brighter magnitudes are higher. Photometric bars include the fitted extra white scatter.
\textbf{(c)} Residuals relative to the full tidal curves. The lines and central 90\% bands show the inferred coherent residual through the first three harmonics, using the correlated photometric likelihood.}
\label{fig:tidephase}
\end{figure*}

\cfref{fig:tidephase} uses the full orbital period and a single ephemeris for the RVs and both optical light curves. Tides elongate the giant along the direction to the companion. Near conjunction we see a smaller projected area, and near quadrature we see the star from the side. Each view occurs twice per orbit, producing two minima and two maxima in brightness. The giant's line-of-sight speed is near an extremum at quadrature. The brightness therefore varies mainly at twice the orbital frequency, giving the 31.66-day period. Eccentricity changes both the separation and the orbital speed, and odd harmonics can shift the brightness extrema. The physical fit predicts offsets of about $+0.005$ and $-0.005$ cycles at maximum and minimum RV.

We estimate the brightness extrema from the free three-harmonic fit with a shared Mat\'ern covariance and compare them with the Keplerian RV extrema. We match the periods of the photometric and orbit-only draws while allowing the orbital and photometric phases to vary independently (Appendix~\ref{app:phot}). In $G$, the maxima occur $-0.005$ [$-0.024$, $+0.011$] and $+0.010$ [$-0.009$, $+0.030$] cycles from maximum and minimum RV, respectively. In $I$ the offsets are $-0.007$ [$-0.025$, $+0.009$] and $+0.004$ [$-0.011$, $+0.022$] cycles. Each interval includes the corresponding offset predicted by the tidal fit. The second-harmonic semiamplitudes are 34.5 [32.5, 36.5] ppt in $G$ and 35.8 [34.2, 37.3] ppt in $I$. The first and third harmonics are smaller (Table~\ref{tab:tideharm}). The magnitude of the later extremum minus the earlier one is $+4.2$ [$-1.8$, $+10.1$] mmag for the $G$ maxima and $+5.6$ [$-1.6$, $+12.2$] mmag for the $G$ minima. In $I$ these differences are $-4.9$ [$-9.3$, $-0.4$] and $+7.0$ [$+2.1$, $+11.8$] mmag. The two halves of the $I$-band wave thus show evidence for asymmetry.

The tidal fit includes the effects of eccentricity and Doppler beaming. It reproduces the dominant harmonic and much of the unequal minimum depth. The largest tension is the difference between the $G$ and $I$ peak-height asymmetries. Its local posterior predictive tail is 0.048. The tail for the largest of the six tested brightness contrasts is 0.20, and the joint test of the first three harmonics in both bands gives 0.22. The residuals allow small band-dependent structure. They give no clear preference for an additional phase-locked component such as irradiation or spots. Appendix~\ref{app:phot} describes the separate eclipse search. The repeatable double wave and its phase support using the tidal response as a density constraint, with the mass estimate conditional on how much of the wave is tidal. These data probe the companion's gravity, which can also be supplied by a close stellar pair.

Removing individual seasons gives orbital periods of 63.3127--63.3235 days. The common period falls inside the 95\% profile intervals of all nine usable seasons. A fit to the first 250 photometric measurements predicts the later time of minimum light to within a day. These timing tests use different masks from the display in \cfref{fig:phase}. Crowding and background affect the TESS amplitude (Appendix~\ref{app:field}). The optical double wave is stronger than in WISE, where the dedicated image reductions give $2.10\pm0.18$\% in $W1$ and $1.72\pm0.23$\% in $W2$ at the second harmonic. Appendix~\ref{app:phot} gives the eclipse, short-period, and phase-stability tests.

\begin{figure*}[!t]
\centering
\includegraphics[width=\textwidth]{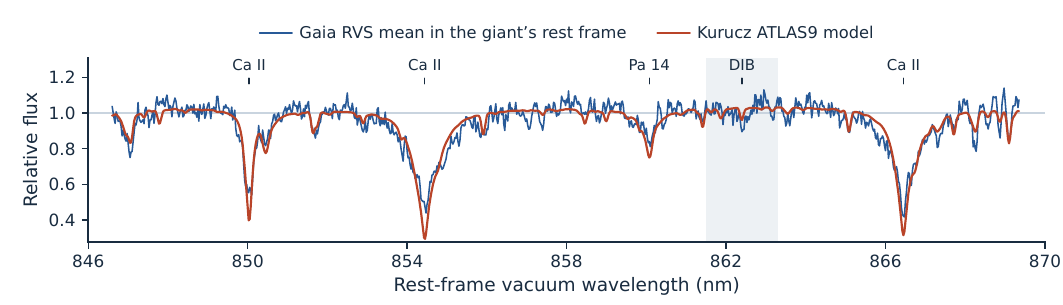}
\caption{\textbf{Mean Gaia RVS spectrum of \gstar{} in the giant's rest frame.}
The mean combines 54 Doppler-corrected epoch spectra. The solar-abundance Kurucz ATLAS9 spectrum \citep{BOSZ2017} uses $T_{\rm eff}=6000$ K, $\log g=1.7$ (cgs), and $v\sin i=16$\,\kms{}, at the RVS resolution ($R=11{,}500$). We fit the continuum and wavelength offset outside the shaded diffuse interstellar band (DIB). The model predicts deeper Ca~II cores than observed. Pa~14 denotes Paschen~14.}
\label{fig:spectra}
\end{figure*}

\subsection{Stellar properties and limits on companion light}

The corrected joint parallax of 0.403 [0.377, 0.429] mas places the binary at about 2.5 kpc. In the reference joint fit with a dark companion, the fluxes and tidal model give $T_{\rm eff}=6072$ [5794, 6345] K and $R_1=19.4$ [18.1, 20.8]\,\rsun{}. The reference extinction parameter is 5.44 [5.22, 5.64] mag at 542 nm, corresponding to $A_G=4.15$ [3.95, 4.33] mag. The derived luminosity is $459$ [377, 559]\,\lsun{}. For comparison, holding the published temperature and atmospheric labels fixed while refitting the flux normalization and extinction at the joint parallax yields $R_1=17.3$--$17.8\,\rsun{}$. The atmospheric parameters alone give a broad constraint on the stellar mass. A fit using spectroscopic gravity and the radius gives $gR_1^2/G_{\rm N}=0.81$ [0.45, 1.72]\,\msun{} assuming undiluted lines and $0.63$ [0.42, 1.12]\,\msun{} with 4\% dilution. The gravity estimates depend on line modeling and share data with our other fits.

The Ca~II triplet dominates the mean spectrum in the giant's rest frame (\cfref{fig:spectra}). The circular RV amplitude obtained directly from the spectra, 76.8 [73.8, 79.8]\,\kms{}, agrees with the catalog-velocity fit. Removing all three Ca~II lines gives 76.9 [73.6, 79.8]\,\kms{}. In the single-secondary search, a peak at least as large as observed occurs in 7.2\% of the grouped sign trials. The spectra have limited sensitivity to a hot or broad-lined component at small light fractions. The Gaia BP/RP fluxes enter the reference SED through the XP bins. We use the 384 of 462 SPHEREx measurements that pass our cuts in a separate check. Their wavelength and orbital phase are correlated (Appendix~\ref{app:phot}).

\begin{table*}[!t]
\caption{Orbital and stellar properties of \gstar{} (OGLE-GD-ELL-009548)}\label{tab:main}
\centering
\footnotesize
\setlength{\tabcolsep}{3pt}
\renewcommand{\arraystretch}{1.00}
\begin{minipage}[t]{0.49\linewidth}
\vspace{0pt}
\begin{tabular*}{\linewidth}{@{\extracolsep{\fill}}lll@{}}
\toprule
\multicolumn{3}{@{}l}{\textbf{Orbital fit (Gaia astrometry and RVs)}} \\
\midrule
Parameter & Unit & Estimate \\
\midrule
Period $P$ & d & $63.298\,[63.254,63.344]$ \\
Eccentricity $e$ & & $0.047\,[0.008,0.092]$ \\
Inclination $i$ & deg & $109.3\,[103.2,115.9]$ \\
Ascending node $\Omega$ & deg & $243.2\,[237.6,248.9]$ \\
Mean longitude $\lambda_{\rm ref}$ & deg & $-70.6\,[-72.9,-68.4]$ \\
Photocenter semimajor axis $a_0$ & mas & $0.184\,[0.160,0.209]$ \\
Corrected parallax $\varpi$ & mas & $0.403\,[0.377,0.429]$ \\
RV semiamplitude $K_1$ & \kms{} & $76.9\,[73.3,80.5]$ \\
Systemic RV $\gamma$ & \kms{} & $-39.2\,[-41.9,-36.6]$ \\
RV mass function $f$ & \msun{} & $2.97\,[2.57,3.40]$ \\
RV jitter $s_v$ & \kms{} & $6.1\,[3.9,8.8]$ \\
Along-scan jitter $s_{\rm AL}$ & mas & $0.012\,[0.001,0.027]$ \\
\bottomrule
\end{tabular*}
\end{minipage}\hfill
\begin{minipage}[t]{0.49\linewidth}
\vspace{0pt}
\begin{tabular*}{\linewidth}{@{\extracolsep{\fill}}lll@{}}
\toprule
\multicolumn{3}{@{}l}{\textbf{Gaia catalog measurements}} \\
\midrule
Quantity & Unit & Value \\
\midrule
R.A. (ICRS, J2017.5) & deg & $228.147874$ \\
Decl. (ICRS, J2017.5) & deg & $-57.901365$ \\
Mean $G$ & mag & $14.130$ \\
Color $G_{\rm BP}-G_{\rm RP}$ & mag & $2.866$ \\
\midrule
\multicolumn{3}{@{}l}{\textbf{Visible star (dark-companion fit)}} \\
\midrule
Temperature $T_{\rm eff}$ & K & $6072\,[5794,6345]$ \\
Radius $R_1$ & \rsun{} & $19.4\,[18.1,20.8]$ \\
Mass $M_1$ & \msun{} & $0.68\,[0.53,0.89]$ \\
Luminosity $L_1$ & \lsun{} & $459\,[377,559]$ \\
Surface gravity $\log g_1$ & cgs & $1.70\,[1.63,1.78]$ \\
Roche-lobe filling $R_1/R_{\rm L,1}$ & & $0.72\,[0.68,0.75]$ \\
Projected rotation $v_1\sin i$ & \kms{} & $19.1\,[5.2,33.9]$ \\
Extinction & mag & $5.44\,[5.22,5.64]$ \\
\bottomrule
\end{tabular*}
\end{minipage}
\par\vspace{6pt}
\begin{tabular*}{\linewidth}{@{\extracolsep{\fill}}llll@{}}
\toprule
\multicolumn{4}{@{}l}{\textbf{Companion properties from the physical fits}} \\
\midrule
Parameter & Unit & Dark companion & Rapidly rotating pair \\
\midrule
Companion mass $M_2$ & \msun{} & $4.62\,[4.06,5.25]$ & $4.57\,[4.01,5.20]$ \\
Companion-to-visible mass ratio $M_2/M_1$ & & $6.8\,[5.3,8.6]$ & $7.1\,[5.5,9.4]$ \\
Companion light fraction $\beta_G$ & \% & $0$ (fixed) & $7.3\,[4.6,12.5]$ \\
\bottomrule
\end{tabular*}
\par\vspace{4pt}
\begin{minipage}{\linewidth}
\footnotesize
Brackets show central 90\% intervals. The node $\Omega$ is measured east of north and $\lambda_{\rm ref}$ is the mean longitude at BJD(TCB) 2457936.875. The physical fits add the SED and light curves. Extinction is defined at 542 nm and the projected rotation speed assumes spin-orbit alignment. Both stars contribute to $M_2$ and $\beta_G$ in the pair model.
\end{minipage}
\end{table*}

\subsection{Joint orbit and masses}

The RV and along-scan fit gives $P=63.298$ [63.254, 63.344] days, $e=0.047$ [0.008, 0.092], $K_1=76.9$ [73.3, 80.5]\,\kms{}, and $i=109.3^\circ$ [$103.2^\circ$, $115.9^\circ$]. The eccentric fit improves $-2\ln\mathcal{L}$ by 4.96 relative to the circular fit for two added parameters. We therefore describe the orbit as nearly circular. The mass function is $2.97$ [2.57, 3.40]\,\msun{}. Adopting $M_1=0.68\,\msun{}$, the edge-on RV-only mass is $4.09$ [3.65, 4.55]\,\msun{}. At the inferred inclination it is higher. A higher mass for the giant also raises the mass required by Equation~(\ref{eq:mass}).

Adding the flux and tidal constraints gives $M_1=0.68$ [0.53, 0.89]\,\msun{} and $M_2=4.62$ [4.06, 5.25]\,\msun{} for the dark model. The giant fills 0.72 [0.68, 0.75] of its Roche-lobe radius and has $\log g_1=1.70$ [1.63, 1.78] in cgs units. In the rapid-pair model the giant mass becomes $0.64$ [0.48, 0.85]\,\msun{} and the combined companion mass is $4.57$ [4.01, 5.20]\,\msun{}. The total mass is similar because both fits constrain the giant's size and degree of distortion. The median ratio of angular photocenter size to predicted angular giant orbit is 0.965 [0.828, 1.104]. The ratio would be unity with negligible companion light and about 0.92 at the median $G$-band light fraction of the pair. Both predictions lie inside the measured interval.

\subsection{Companion comparison and robustness}

The dark model has the lowest deviance in the reference comparison. The rapid pair increases the minimum $C=-2\ln\mathcal{L}$ by 0.416 and gives a dark-to-pair evidence ratio of 1.65. The sampling uncertainty on $\ln(Z_{\rm dark}/Z_{\rm pair})$ is about 0.005. A repeat with longer chains gives 1.66. Table~\ref{tab:compare} gives the other alternatives. Across the longer runs the largest individual and ensemble split statistics were 1.006 and 1.020, respectively, and the smallest effective sample size for an estimated mean was 13,224. The single main-sequence, rapidly rotating, and near-critical models have larger reference evidence ratios of 1044, 580, and 134, with minimum $\Delta C=6.33$, 5.85, and 3.59, respectively. The rapid pair has a median total luminosity of $65\,\lsun{}$ and contributes 7.3 [4.6, 12.5]\% of the $G$-band light. In contrast, the single rapid rotator has a median luminosity of $315\,\lsun{}$. The companion light in $u$ for the rapid-pair model is 22.4 [12.0, 37.1]\%, compared with 6.4 [4.1, 11.5]\% in the RVS band.

In five separate evolutionary examples the pair contributes only 3.93--4.33\% of the continuum around 860 nm. No injection at the predicted brightness recovers the correct inner period as the strongest significant peak in the current RVS data. These examples are viable at the observed sensitivity. Applying the public Gaia averaging and an alternative blue flux calibration changes the dark-to-pair evidence ratio to 0.40, with median masses of $4.60$ and $4.71\,\msun{}$. Normalizing the pair prior within its mass grid alone gives a ratio of 0.978. The apparent preference over the best pair is sensitive to these choices.

An unequal split of the astrometry gives inclinations of $86.34^\circ$ and $112.38^\circ$. A balanced split reduces the difference to $6.04^\circ$. At the original sampling, 161/2,048 empirical noise simulations give a difference at least as large as $26.03^\circ$. The separate 9.25-day astrometric alias can also be produced by sampling a 63-day orbit. Both features in the phase-distance statistic disappear after subtracting the RV-ephemeris orbit. Appendix~\ref{app:orbit} gives the full reduction tests. The RV amplitude and physical period are less sensitive than the astrometric inclination or the preference between companion models.

\section{Discussion}\label{sec:discussion}

\subsection{Evidence for a dark companion}

A single black hole can supply the dynamical mass while the giant supplies the observed light. This interpretation gives the best fit in our reference comparison. The RV amplitude is recovered from several parts of the spectrum, and the shape of the astrometric orbit predicts a comparable amplitude. An unrelated Gaia calibration signal would have to reproduce the spectroscopic period and its orbital phase while an independent OGLE light curve varies at twice the same frequency. The RVs set the mass scale through the mass function. The astrometry constrains the inclination, and the giant's radius and tidal response constrain its mass. Together these measurements put the companion near $4.6\,\msun{}$. For a single dark object, such a mass is consistent with a black hole. Even using the RVs alone and taking $M_1$ to zero, simulations with a $2.35\,\msun{}$ companion yield a discrepancy as large as observed in only 81/16,384 trials. This is a test at a specified mass ceiling and cadence, with the neutron-star limit itself uncertain.

The angular orbit is close to the size expected if the giant dominates the flux. Its photosphere can also account for the SED, and tidal distortion accounts for the dominant light-curve harmonic without requiring a bright irradiating source. Single-star companions of the inferred mass introduce blue light, heating, and a displacement of the photocenter. Those predictions generally worsen the joint fit. The rapid pair evades much of this penalty by dividing the mass between two fainter stars. The X-ray and radio measurements permit weak accretion for several types of remnants (Appendix~\ref{app:remnant}).

\subsection{Stellar and multiple alternatives}

A single luminous star at the inferred companion mass would generally add more optical and blue light and produce a larger heating signal. Rapid rotation broadens and shallows the absorption lines. Gravity darkening can also reduce the flux seen by an equator-on observer. The near-critical model explicitly allows these effects. Its best fit is relatively close to the dark fit, while its integrated likelihood is smaller under the adopted grid. Hiding a star with a warm disk faces a different constraint. A smooth Be disk can attenuate the direct starlight in our calculations, but the disk's own emission restores much of the lost optical flux. An enveloping dust screen would intercept more luminosity than the infrared limits permit over a broad range of temperatures. Localized, cold, or patchy obscuration remains less constrained (Appendix~\ref{app:disk}).

Two stars produce less light than one of their total mass. This makes a close pair the strongest alternative, especially with rotational line broadening. In the RVS band, the broad, shallow features from the inner stars move by much more than the RV of their common center of mass. Stacking at the outer velocity can therefore smear the very lines needed to identify the pair. The measured photocenter ratio has insufficient precision to resolve the typical 8\% difference between these hypotheses. Three-body calculations of illustrative 1.99--3.18-day pairs predict perturbations far below the current measurement errors. After refitting a Keplerian orbit, the median rms RV residuals range from 41 to 78 m\,s$^{-1}$ and the along-scan residuals are below $0.1\,\mu$as. The reference dark and rapid-pair fits therefore describe much the same outer orbit. A star with a remnant and some combinations of heavy remnants also remain possible. Tests of a pair's stability and detectability constrain specified configurations and do not fix their occurrence rates.

\subsection{Comparison with Gaia black holes}

The official DR4 solutions give periods and eccentricities of approximately 185 days and 0.43 for Gaia BH1, 1,277 days and 0.52 for Gaia BH2, and 4,400 days and 0.74 for Gaia BH3 \citep{Gaia2026BH}. BH1 has a Sun-like visible star, while BH2 and BH3 have giant companions \citep{ElBadry2023BH1,ElBadry2023BH2,Gaia2024BH3}. Our candidate has a shorter, less eccentric orbit than those three. The giant's ellipsoidal wave supplies a density constraint in this system. The resulting mass estimate depends on how we model the distortion. The new DR4 sample spans a much wider range of periods. Gaia BH4 has a 1.88-day, nearly circular orbit and displays modulation at half its orbital period, while Gaia BH17 has a 21.65-day orbit and is also consistent with low eccentricity \citep{Gaia2026BH}. G3425 is a useful comparison outside the official sample. It too has a giant and nearly circular orbit, with a reported companion mass of $3.6^{+0.8}_{-0.5}\,\msun{}$ and a much longer period of approximately 880 days \citep{Wang2024MassGapBH}.

\subsection{Relevance to the lower mass gap}

In the reference dark model, 84.5\% of the retained draws place the companion in the interval $2.5$--$5\,\msun{}$. The corresponding fraction for the total mass of the rapid pair is 87.7\%. These are conditional probabilities for a mass range, and the direct evidence for the nature of that mass is much weaker. The upper end of the dark interval also extends above $5\,\msun{}$. The mass-gap designation refers to a candidate with substantial posterior support inside a commonly used range, whose placement depends on how the giant and its light curve are modeled.

The official Gaia spectroscopic branch applies a lower companion-mass threshold of $5\,\msun{}$ along with other cuts, so our comparison to that sample cannot establish a lower edge to the distribution \citep{Gaia2026BH}. \citet{Shui2026Paucity} find a paucity at low inferred masses in a wider Gaia DR4 population restricted to binaries with main-sequence visible stars. A system with a stripped giant would represent a different selection and evolutionary channel. In merging binaries, inferred depletion depends on the adopted population model and the treatment of the heaviest neutron stars \citep{LVK2024GW230529,LVK2026GWTC5Pop}. Confirmation of an individual low-mass black hole would establish an example in a detached binary. Inferring its prevalence would require a selection function across orbital period, mass ratio, light ratio, and visible-star evolutionary state.

\subsection{Evolutionary interpretation}

The reference giant is large and luminous for a mass of about $0.7\,\msun{}$. This favors a history of envelope loss if the tidal density and inferred radius are accurate. Mass transfer can also contribute to a low eccentricity, although the present orbit does not specify the history of tidal dissipation, angular-momentum loss, or remnant formation. One MESA calculation with a $3.17\,\msun{}$ donor and a point-mass accretor evolves to 63.316 days, $R_1=20.35\,\rsun{}$, and $T_{\rm eff}=6050$ K. The predicted donor mass of $0.465\,\msun{}$ falls below the reference tidal interval. This example shows how stripping can produce a star in the observed part of the color--magnitude diagram without establishing the actual donor mass or an initial binary configuration.

We also find detached inner pairs under prescribed mass-transfer and angular-momentum histories. Some prograde paths require redistribution of angular momentum by gas that is absent from the ballistic stream model. The existence of stable configurations motivates their consideration. No formation-rate calculation calibrated for this giant and inner-binary parameter range selects between the dark and luminous alternatives (Appendix~\ref{app:evol}).

\subsection{Systematic uncertainty and follow-up}

The statistical intervals in Table~\ref{tab:main} condition on one reduction and a tidal model. The astrometric phase coverage, parallax offset, and blue flux calibration dominate some of the uncertainty in companion light. Changing the giant's atmospheric abundances or the allowed companion mass grid can alter the evidence ratio. Spot modulation could change the giant's inferred density if some of the observed double wave is not tidal. For example, assigning half the observed harmonic to spots in phase with the tidal modulation gives a median companion mass of $5.19\,\msun{}$, compared with $4.55\,\msun{}$ for one synchronous tidal fit. The persistence of the wave near the RV extrema and across bands favors a tidal interpretation (\cfref{fig:tidephase}). The small differences between the two halves of the wave allow other contributions, including spots. Epoch spectra and the catalog RVs share photons and supply complementary fits to the same measurements.

The most informative additional observations are high-resolution blue-optical spectra near both RV extrema, where the separation of the giant from the companion's outer velocity is largest. Repeats spaced by hours and on adjacent nights can sample the much faster inner motion. Broad absorption in He~I or Mg~II, with two velocities whose barycenter moves in antiphase with the giant, would favor a stellar pair. Single-star line fits around the giant's velocity also test its gravity, rotation, and the Gaia mass function. A spectroscopic nondetection would constrain the pair only where injections with the actual cadence, noise, and line widths demonstrate high recovery. The UVES forecasts in Appendix~\ref{app:observe} show substantial variation in recovery across the viable configurations.

\section{Conclusions}\label{sec:conclusions}

We identify \gstar{} as a candidate mass-gap black hole in a 63.3-day binary. The astrometry and RVs recover the orbital clock, and long-baseline photometry independently recovers its strongest tidal harmonic. Interpreting the giant's deformation as ellipsoidal variability gives a total dark companion mass of $4.62$ [4.06, 5.25]\,\msun{}. A black hole can supply this mass while remaining consistent with the measured photocenter, SED, and spectrum. It gives the best fit in the reference comparison. A close pair of rapidly rotating stars provides a viable fit at nearly the same total mass, and the model preference depends on the calibration and priors. Independent blue-optical spectra can test the main remaining stellar explanation.

\section{Data and Code Availability}
The observational data used in this study are publicly
available through the respective survey archives.
The data selection and analysis procedures are described
in Sections~2 and~3 and Appendices~A--K.
The analysis code, data masks, posterior samples, and
figure data are not yet publicly archived.

\begin{acknowledgments}
We thank Steven Stetzler for helpful discussions.
This work makes use of data from the European Space Agency
(ESA) mission \textit{Gaia}, processed by the Gaia Data
Processing and Analysis Consortium (DPAC).
Computations were performed on a computing cluster operated
by the Department of Astronomy at the University of
Washington in Seattle.
We used large language models (Claude and Claude Code,
Anthropic, and Codex, OpenAI) in this work to
assist with the development and execution of the analysis pipeline,
data analysis, preparation of
figures and tables, and revision of the
manuscript. The author designed the analysis, made the scientific
decisions, reviewed and verified the code, results, and
manuscript, and takes full responsibility for the scientific
content and conclusions of this work.
\end{acknowledgments}

\facilities{Gaia, TESS, WISE, NEOWISE, VST, VISTA, Spitzer, SPHEREx, Swift, Herschel, MeerKAT}
\software{Astropy, NumPy, SciPy, Matplotlib, Korg, MESA, GYRE, REBOUND, PHOEBE}

\appendix
\def\theHequation{appendix.\Alph{section}.\arabic{equation}}
\section{Multiwavelength Cutouts of the Field}\label{app:field}

\begin{figure}[!h]
\centering
\includegraphics[width=0.955\linewidth]{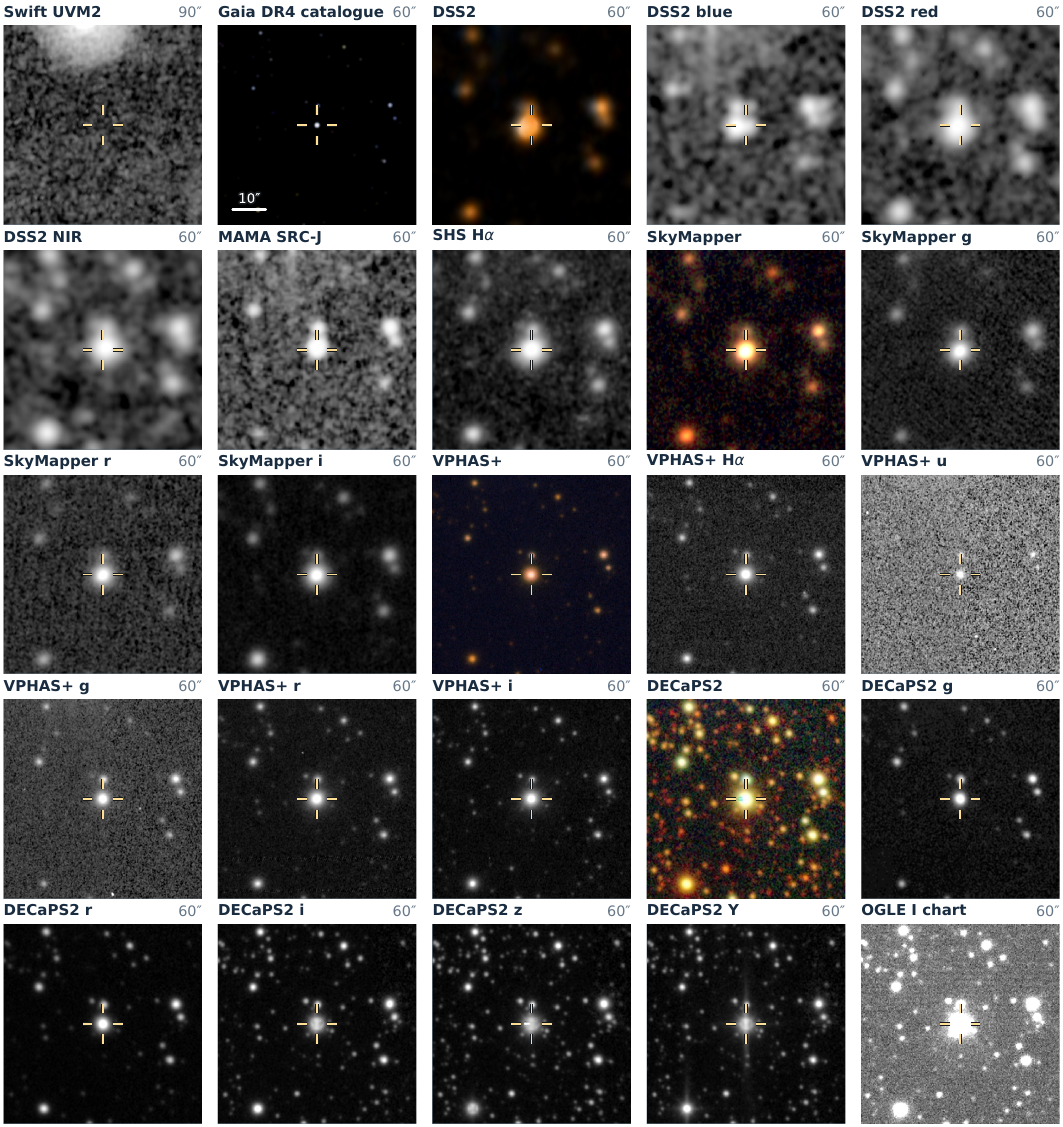}
\caption{\textbf{Ultraviolet and optical views of \gstar{}.}
The Gaia DR4 panel renders catalog positions and fluxes with a Gaussian dispersion of $0\farcs30$. Other panels include Swift UVOT, photographic surveys, SkyMapper, VPHAS+, DECaPS2 \citep{Saydjari2023}, and the OGLE $I$-band finding chart.}
\label{fig:field-uvopt}
\end{figure}

\begin{figure}[!ht]
\centering
\includegraphics[width=0.955\linewidth]{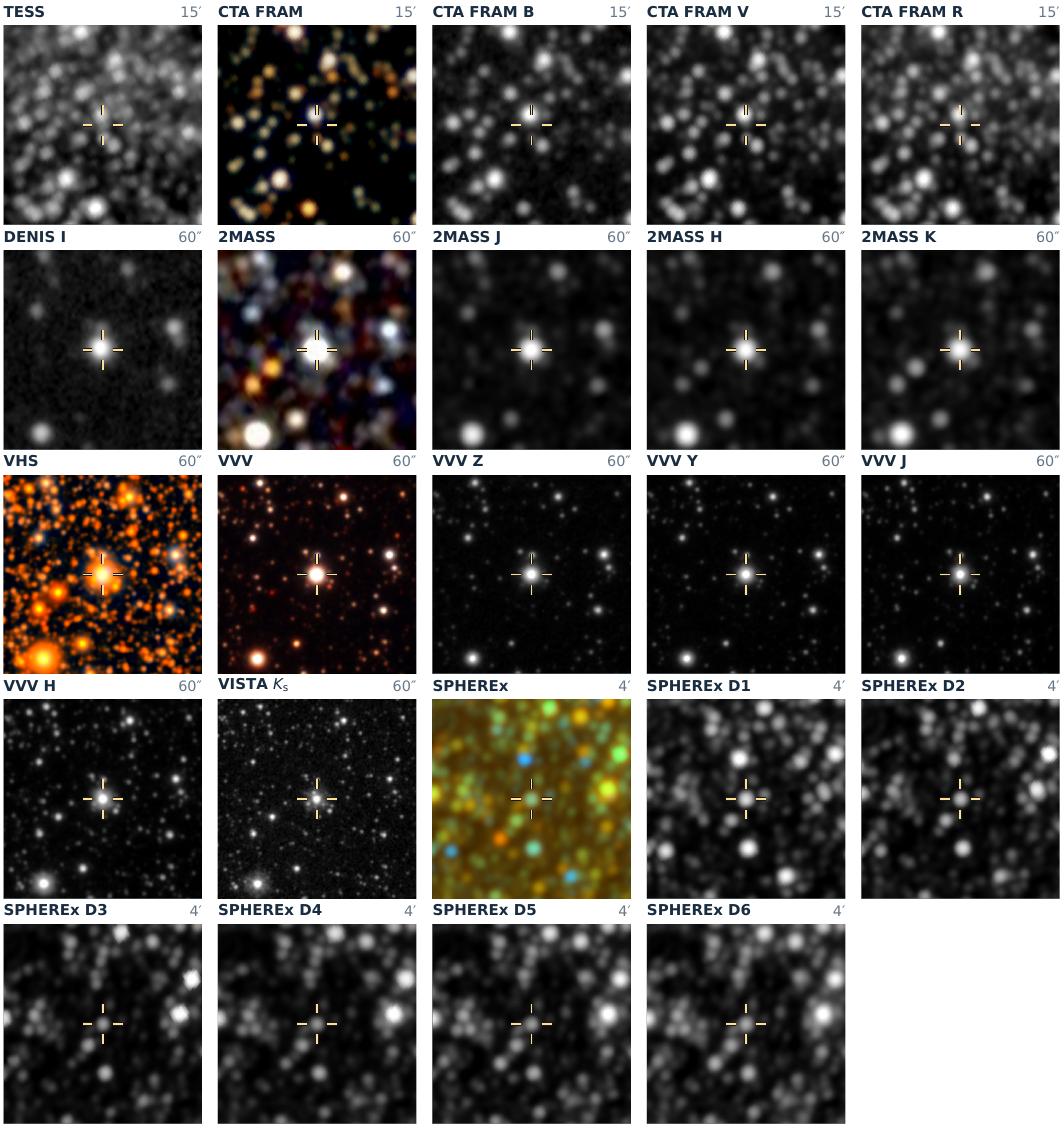}
\caption{\textbf{Wide-field optical and near-infrared views of \gstar{}.}
The TESS and CTA FRAM images cover $15'$ on a side. DENIS, 2MASS, and the VISTA images show the central $60''$. The SPHEREx views show the same $4'$ field in a color composite and across six detector bands.}
\label{fig:field-nir}
\end{figure}

\begin{figure}[!ht]
\centering
\includegraphics[width=0.955\linewidth]{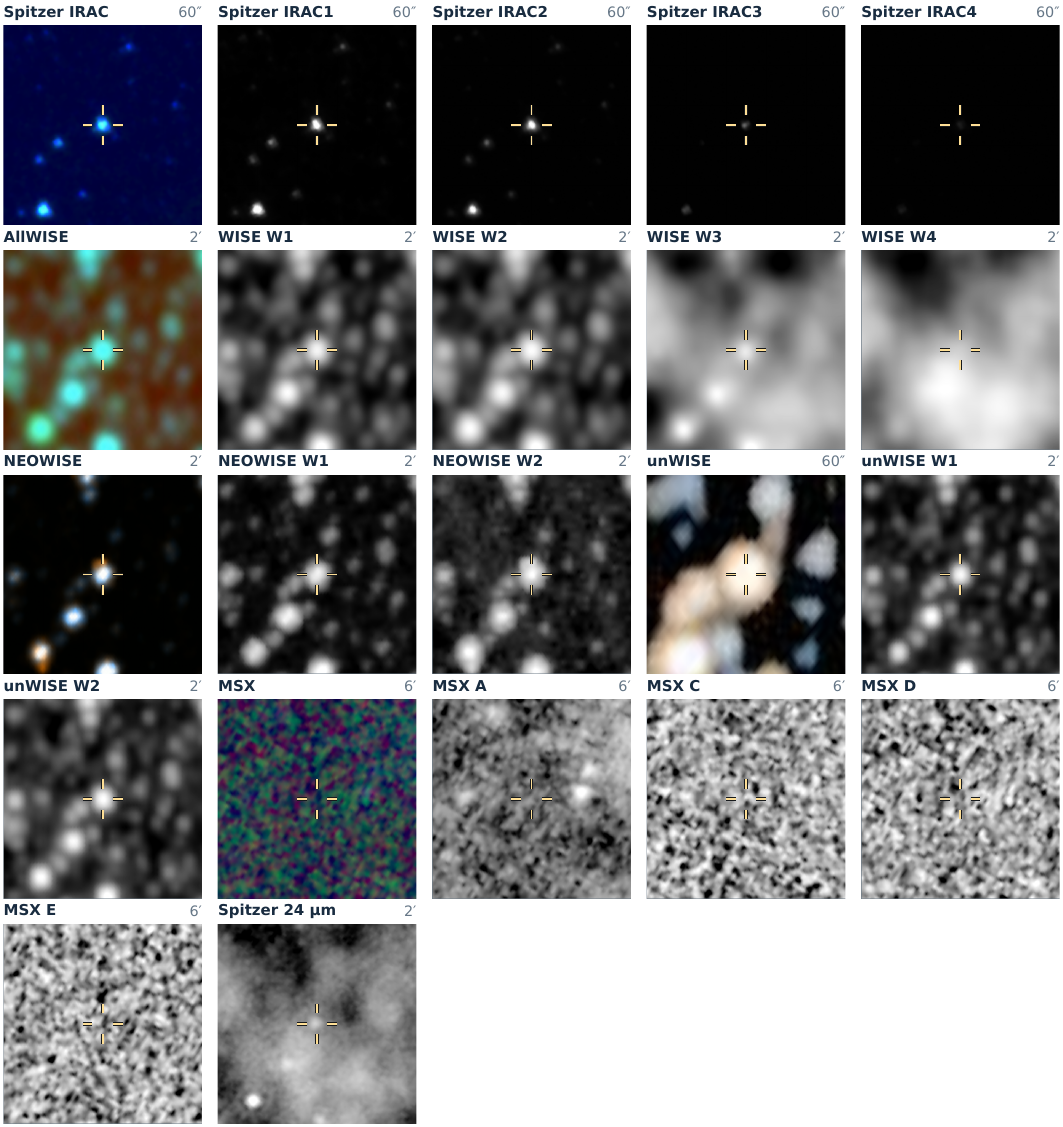}
\caption{\textbf{Mid-infrared views of \gstar{}.}
The panels show Spitzer IRAC and MIPS, WISE, NEOWISE, unWISE \citep{Lang2014}, and MSX. The angular resolution and background structure differ across the bands.}
\label{fig:field-midir}
\end{figure}

\begin{figure}[!ht]
\centering
\includegraphics[width=0.955\linewidth]{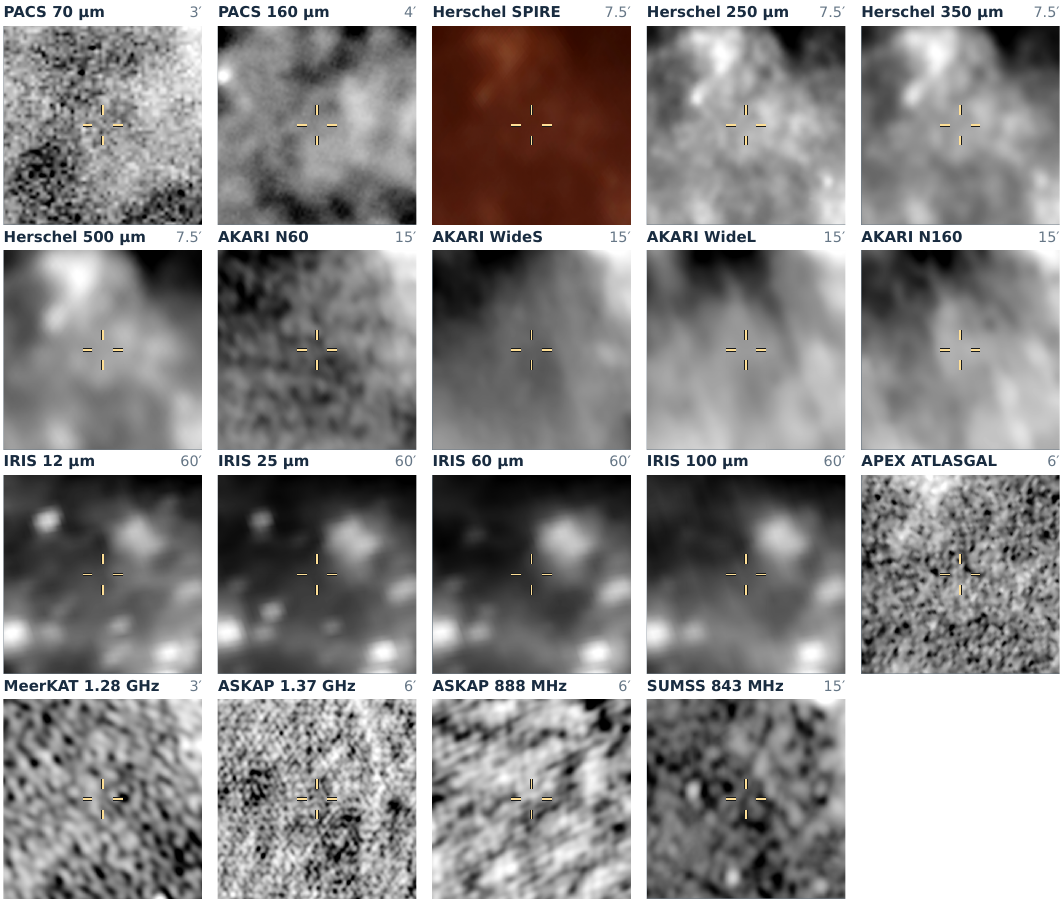}
\caption{\textbf{Infrared, submillimeter, and radio views of \gstar{}.}
We show the field in Herschel PACS and SPIRE, AKARI, IRIS, APEX ATLASGAL, MeerKAT, ASKAP, and SUMSS. Each panel is centered on the same position despite the different fields of view.}
\label{fig:field-radio}
\end{figure}

\begin{figure}[!ht]
\centering
\includegraphics[width=0.955\linewidth]{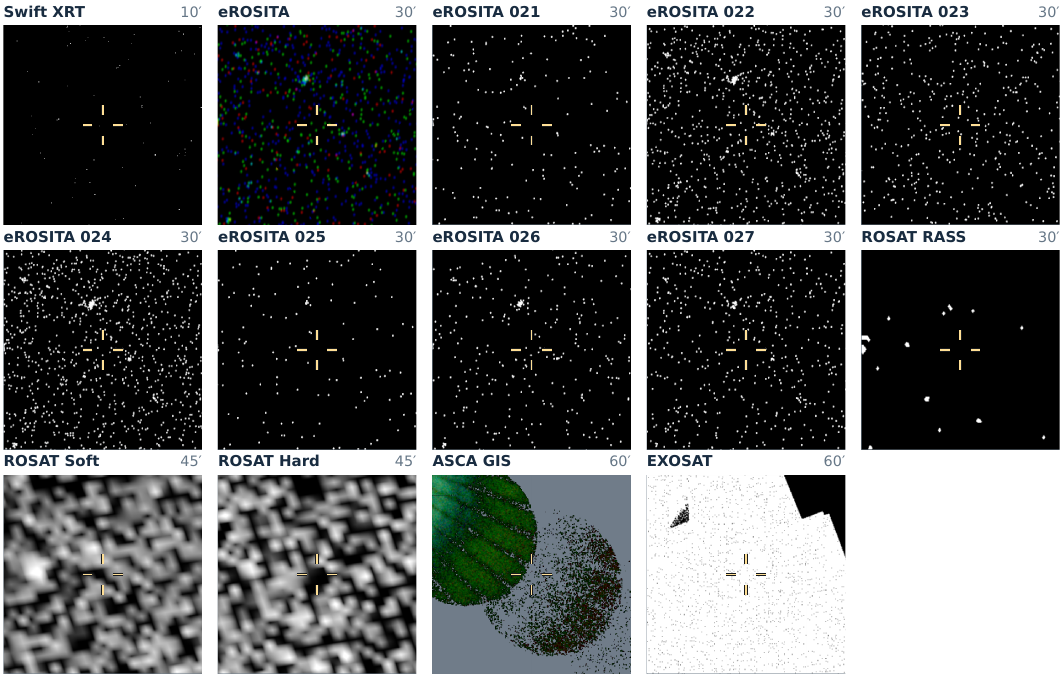}
\caption{\textbf{X-ray views of \gstar{}.}
The Swift XRT panel sums raw counts from three visits. The other panels show the available eROSITA, ROSAT, ASCA, and EXOSAT maps. The atlas displays the field and coverage. Quantitative limits use the separate X-ray analysis in Appendix~\ref{app:remnant}.}
\label{fig:field-xray}
\end{figure}

Figures~\ref{fig:field-uvopt}--\ref{fig:field-xray} show 104 views centered on the Gaia position of \gstar{}. North is up and east is left. Each panel gives the width of the field and uses its own intensity stretch. The central ticks mark the Gaia position, including in images without a detection. Most panels use Hierarchical Progressive Survey (HiPS) products \citep{Fernique2015}. The narrow-field images resolve stars that can blend with the target at lower angular resolution. The wide-field views show diffuse emission and other sources that can affect background estimates. The images provide context for the crowding tests in Appendix~\ref{app:star}.

\clearpage

\clearpage

\clearpage

\clearpage

\clearpage

\section{Astrometric and Spectroscopic Orbital Fits}\label{sec:methods}

\textit{Astrometry.} We combined 1,082 Gaia detector measurements into 127 along-scan positions \citep{Hernandez2026DR4Astrometry}. For a scan angle $\psi$ measured east of north, the projected orbital displacement is $\Delta\alpha^*\sin\psi+\Delta\delta\cos\psi$. At each epoch, we added this displacement to the contributions from position, proper motion, parallax, and color. The astrometry alone determines the orientation of the orbit up to a $180^\circ$ ambiguity in the ascending node, which we resolve using the RVs.

To correct for systematic offsets, we subtracted the mean residual of nearby stars of similar color observed during the same scan. This correction is independent of the trial period. We also subtracted the provisional DR4 parallax zero point of $-0.0628$ mas \citep{GaiaDR4Doc}. The calibration coefficients give a formal uncertainty of 0.0012 mas. We adopted 0.007 mas to allow for additional systematic errors and repeated the fit with 0.020 mas.

Fitting the astrometry alone near 63 days, we obtained $P=63.408$ [63.253, 63.577] days, $i=106.7^\circ$ [$99.0^\circ,114.2^\circ$], $a_0=0.175$ [0.149, 0.202] mas, and $\varpi=0.405$ [0.377, 0.432] mas. For a dark companion, this orbit predicts $K_1=71.7$ [61.2, 84.0]\,\kms{} (\cfref{fig:orbitchecks}b). Agreement with the RVs contributed to our selection of this system.

\textit{Radial velocities.} Of the 52 unflagged RVs, nine include deblended detector measurements. Excluding these nine, we recovered the catalog period of 63.29995 days and obtained $\chi^2=138.65$ for 37 degrees of freedom. Applying the catalog uncertainty scaling, we reproduced all 15 correlation coefficients to within $1.1\times10^{-6}$.

Two unflagged RVs differ from the joint Gaussian fit by more than 50\,\kms{}. We therefore fit all 54 RVs using a Student's $t$ distribution with four degrees of freedom. We retained Gaussian errors for the astrometry and fit additional scatter separately for the two data sets. From the RVs alone, we obtained $P=63.289$ [63.242, 63.336] days, $K_1=77.2$ [73.5, 80.8]\,\kms{}, and $f=3.01$ [2.59, 3.44]\,\msun{}. In the joint fit, allowing for eccentricity decreased $-2\ln{\cal L}$ by only 4.96 for two additional parameters.

\textit{Companion light.} We calculated the semimajor axis of the giant's orbit from $a_1=PK_1\sqrt{1-e^2}/(2\pi\sin i)$ and obtained $0.474$ [0.447, 0.506] au. For a constant companion fraction $\beta_G$ of the total $G$-band flux and $a_1$ in au,
\begin{equation}
 \frac{a_0}{\varpi a_1}=\left|1-\beta_G(1+M_1/M_2)\right|.
 \label{eq:photocenter}
\end{equation}
For $M_1/M_2=0.14$ and $\beta_G=0.07$, this ratio is 0.92. Omitting the parallax zero-point correction would increase the measured ratio from 0.965 to 1.14.

\section{Sensitivity to the Gaia Scanning Law}\label{app:orbit}

In separate period searches, the strongest peaks occur at 63.310 days in the 52 unflagged RVs and 63.400 days in the 127 along-scan positions. Fixing the period at the nominal 62.97-day precession period increases $-2\ln{\cal L}$ for the RVs by 43.5. This test uses a fixed period. It does not account for all effects of Gaia's changing scan direction.

The DR4 scan-angle statistic of 2.58 falls below the flag threshold of 5 \citep{Gaia2026BH}. We also tested whether observations close in orbital phase have similar astrometric displacements after accounting for scan angle \citep{Binnenfeld2023,Binnenfeld2026}. The strongest correlation occurs at 9.253 days.

To determine whether the sampling could produce this peak, we injected the 63-day orbit at the observed epochs and scan angles. The 9.25-day peak exceeded the 63-day peak in 974 of 2,048 Gaussian simulations. Only 21 reproduced a difference as large as observed after the field correction, compared with 224 before the correction. Both peaks disappear when we subtract the orbit at the RV ephemeris. The sampling can therefore produce the alias, although its observed strength is unusual.

We repeated our blind search over periods of 1--3,000 days using noise drawn from 100 nearby stars of similar color. We recovered 97.8\% of 540 injected dark companion orbits and 96.1\% of an additional 540 orbits with 80\% of the original angular amplitude. We counted a recovery if the frequencies agreed to within half the inverse time span. Among 40,580 nearby sources, eight showed at least as much improvement as our target at the fixed RV ephemeris before the field correction. This test does not measure the false-positive rate of a blind search over many periods.

\begin{table}[htbp]
\caption{Sensitivity of the astrometric orbit to data reduction and resampling}\label{tab:resampling}
\centering
\footnotesize
\setlength{\tabcolsep}{2pt}
\begin{tabular*}{\linewidth}{@{\extracolsep\fill}lllrrrrrr@{}}
\toprule
Cuts & Field & Unit & Close & Alias & $Q_{16,84}(P)$ & $Q_{16,84}(a_0)$ & $D_{500}$ & $D_{5000}$ \\
\midrule
Adopted & No & Transit & 4942 & 23 & $[63.26,63.51]$ & $[0.176,0.229]$ & 2.17 & 2.20 \\
Default & No & Transit & 4576 & 163 & $[63.19,63.49]$ & $[0.182,0.270]$ & 4.07 & 4.19 \\
Adopted & Yes & Transit & 4906 & 55 & $[63.26,63.49]$ & $[0.172,0.207]$ & 1.37 & 1.45 \\
Default & Yes & Transit & 4520 & 220 & $[63.18,63.47]$ & $[0.174,0.244]$ & 2.59 & 3.23 \\
Adopted & Yes & Group & 4549 & 119 & $[63.23,63.54]$ & $[0.174,0.245]$ & 3.57 & 3.32 \\
Default & Yes & Group & 3670 & 374 & $[9.26,63.51]$ & $[0.175,0.301]$ & 506.18 & 506.18 \\
\bottomrule
\end{tabular*}
\par\vspace{3pt}
\begin{minipage}{\linewidth}
\footnotesize
Field indicates whether we subtracted offsets shared by nearby stars. Of 5,000 fits with $e\leq0.9$, Close counts periods within 1\% of the full-data value and Alias counts periods between 9.1 and 9.4 days. $Q_{16,84}$ gives the 16th and 84th percentiles in days for $P$ and mas for $a_0$. For $N$ resamples, $D_N$ is the largest displacement of either percentile from the full-data estimate in units of 0.107 days or 0.0201 mas. The DR4 threshold is 3.5.
\end{minipage}
\end{table}

Table~\ref{tab:resampling} shows the sensitivity of the recovered orbit to the choice of detector cuts and resampling unit. With the default cuts in the public Gaia software, the fit fails the DR4 stability criterion in several cases. The largest deviations occur when we resample groups of closely spaced observations. Since Gaia DR4 provides no astrometric orbit for this source, we cannot repeat the catalog test exactly.

\textit{Inclination.} Removing the field correction changes the inferred inclination by approximately $5^\circ$. Omitting each of 42 groups in turn gives $i=107.8^\circ$--$111.0^\circ$ in local Gaussian fits. Allowing measurements within a group to share 70\% of the additional variance changes $i$ by only $0.1^\circ$.

When we allow separate inclinations before and after J2017.5 in the joint fit with a Student's $t$ RV likelihood, we obtain $86.34^\circ$ from the first 36 positions and $112.38^\circ$ from the remaining 91. A blind search of the early astrometry alone does not recover the orbital period. Splitting the data into two equally sized samples reduces the difference to $6.04^\circ$. At the original epochs, 161 of 2,048 simulations of a common orbit with noise from nearby stars reproduce a difference of at least $26.03^\circ$. Using a covariance estimated from the field, we find 247 of 2,048. The range in Table~\ref{tab:main} is conditional on the adopted astrometric reduction.

After subtracting the orbit, we found higher periodogram peaks in 85\% of RV resamples and 52\% of astrometric resamples than in the corresponding residuals. Neither data set requires an additional orbit.

\section{Properties of the Giant and the Search for Additional Spectral Lines}\label{app:star}

\textit{Stellar parameters.} \citet{GarciaMoreno2026MassTransfer} report $T_{\rm eff}=7429\pm293$ K, $\log g=1.95\pm0.36$ (cgs), and $M_1=2.81\pm0.52$\,\msun{}. These estimates share photometry with our analysis. The central mass and gravity imply $R_1=29.4$\,\rsun{}. We compared the predicted and measured fluxes at their catalog distance of 2.95 kpc using $E(B-V)=1.65$ mag and the extinction law of \citet{Gordon2023Extinction}. The predicted star is brighter than observed by 1.52 mag in $G$ and 0.88 mag in $K_{\rm s}$. A second catalog gives $E(B-V)=2.24$ mag. Our orbital parallax favors a distance of about 2.5 kpc. The differences in predicted brightness illustrate the sensitivity to the stellar parameters. Their joint covariance is unknown.

\begin{figure}[htbp]
\centering
\includegraphics[width=.98\linewidth]{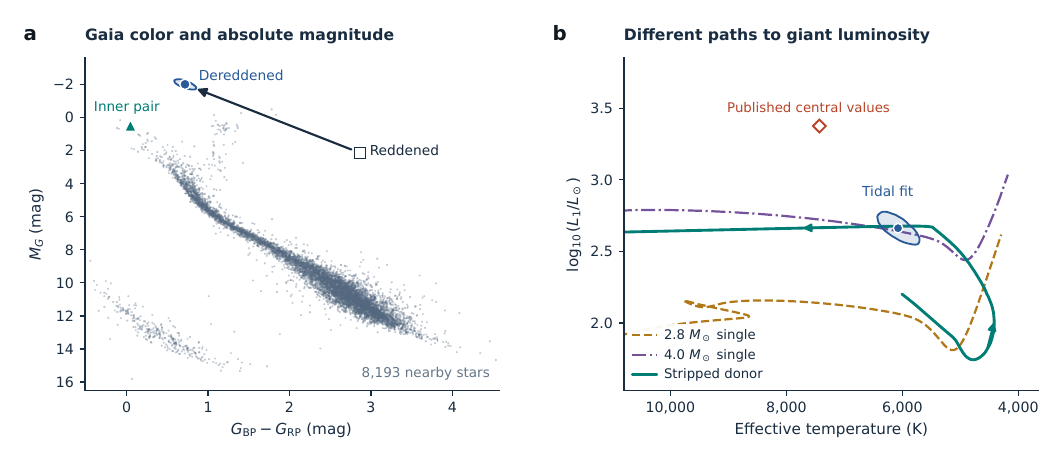}
\caption{\textbf{Comparison of the giant with single and stripped stars.}
\textbf{(a)} Position of the system before (square) and after (circle) correcting for extinction. Gray points show nearby Gaia stars without extinction corrections. The triangle marks the combined light of the two inner stars in the rapid rotator model.
\textbf{(b)} Evolutionary tracks of single stars and a stripped donor. The diamond corresponds to the published mass, surface gravity, and temperature \citep{GarciaMoreno2026MassTransfer}. Blue contours enclose approximately 90\% of our posterior samples for a dark companion.}
\label{fig:stars}
\end{figure}

As shown in \cfref{fig:stars}, a normal star of approximately $4$\,\msun{} can occupy the same region of the color--magnitude diagram as the stripped giant. At $M_1=4\,\msun{}$ held fixed, the RV and astrometric orbit requires $M_2=8.00$ [7.18, 9.00]\,\msun{}.

\textit{Single secondary.} We fit all 54 RVS spectra on the original 846--870 nm wavelength grid. \cfref{fig:spectra} shows the mean spectrum and its alignment in the giant's rest frame. Fitting the spectra directly gives a circular RV semiamplitude of 76.8 [73.8, 79.8]\,\kms{}, compared with 76.9 [73.6, 79.8]\,\kms{} after masking all three Ca~II lines. These measurements use the same spectra as the Gaia RVs.

We searched for absorption lines moving in antiphase with the giant using 145 templates spanning 5,500--16,000 K and projected rotation speeds up to 350\,\kms{}. For each template we fit the giant's spectrum and a smooth continuum for each visit. We applied a common random sign to each of 31 groups of visits, using the same signs for all templates. A peak at least as strong as the observed one occurred in 7.2\% of these searches.

For $K_2=13$\,\kms{} and $v\sin i=20$\,\kms{}, a 9,000 K star must supply 33\% of the local continuum for 95\% recovery at a global 1\% false-alarm threshold. At $v\sin i=100$\,\kms{} the required fraction rises to 83\%. Injecting a rapid rotator contributing 15.2\% near 860 nm changes the measured $K_1$ by $-0.33$ [$-0.81,+0.12$]\,\kms{}. A cool, inflated star contributing 28.3\% biases $K_1$ by $-11.4$\,\kms{}, but we recover this star in every test with a matching template.

As a check, we recovered a broad component with an RV semiamplitude of 3.61\,\kms{} in archival optical spectra of HR~6819. Restricting the wavelength range to the RVS band yielded 5.18 or $-0.01$\,\kms{}, depending on the visits included.

\textit{Abundances and emission.} Absorption near 868 nm may indicate enhanced nitrogen in the giant. In an initial fit with 7\% additional featureless continuum, limiting [N/Fe] to $+0.45$ increases the weighted loss by 27.96. Masking seven nitrogen windows reduces this difference to 0.70. Blending with sulfur lines and sensitivity to the adopted atmosphere preclude a reliable abundance measurement. Neither the Gaia prism spectra nor the narrowband images establish H$\alpha$ emission.

\textit{Three-component spectra.} A close pair orbiting the giant would have two sets of lines, each moving with both the outer and inner orbits. For example, in one of our evolutionary models the two stars orbit each other every 3.18 days with RV semiamplitudes of approximately 111\,\kms{}. The RV semiamplitude of their center of mass in the outer orbit is only 8.5\,\kms{}. Shifting the spectra to the rest frame of the pair's center of mass would smear the lines of both stars.

\begin{figure}[htbp]
\centering
\includegraphics[width=.97\linewidth]{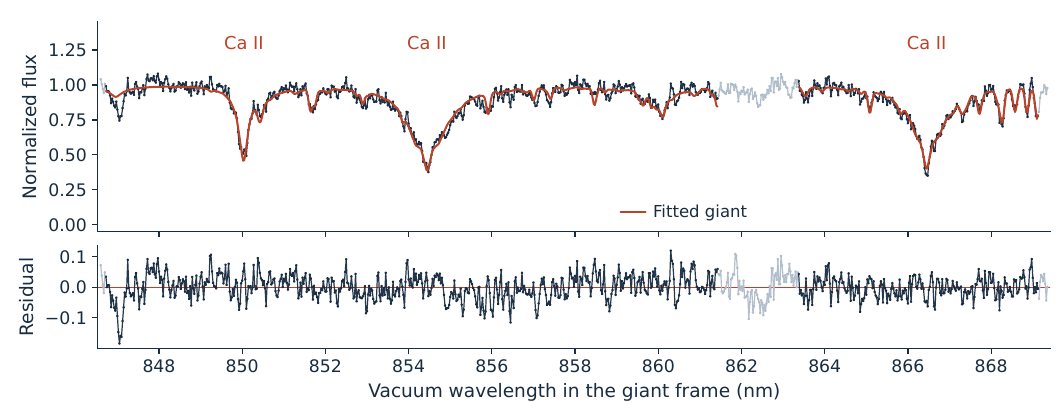}
\caption{\textbf{Spectrum of the giant and residuals.} We combined the RVS spectra in the rest frame of the giant and fit a Korg template with $T_{\rm eff}=6000$ K, $\log g=1.7$, and $v\sin i=16$\,\kms{}. Gray points indicate masked pixels. Allowing the line depths to vary can absorb the dilution due to a companion. The lower panel shows the residuals at the same wavelengths.}
\label{fig:rvsres}
\end{figure}

We therefore added two rotationally broadened model spectra to the spectrum of the giant. At each observed epoch, we shifted each spectrum using the corresponding three-body trajectory, applied the RVS response, and refit the giant and the continuum on the observed wavelength grid (\cfref{fig:rvsres}). Our search included 1,458,030 templates spanning a range of inner orbits and line profiles. To account for the number of trials and correlations between neighboring pixels, we applied a common random sign to the residuals in each of 31 groups of visits and recorded the maximum over the full search. We also repeated the tests using differences between spectra of field stars.

\begin{figure}[htbp]
\centering
\includegraphics[width=\linewidth]{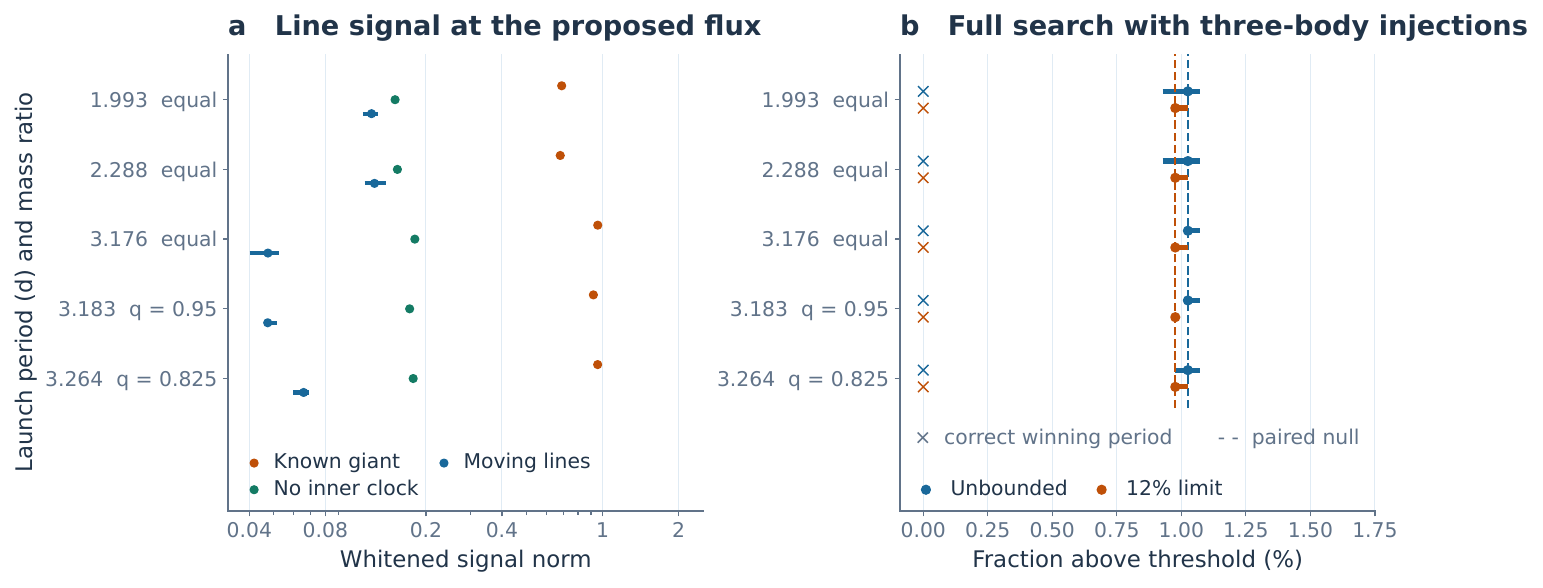}
\caption{\textbf{Recovery of two injected stellar spectra.}
\textbf{(a)} Strength of the injected signal in units of the adopted noise before and after fitting the giant.
\textbf{(b)} Fraction of trials exceeding the search threshold with the companion light fraction free or limited to 12\%. Dashed lines show the corresponding fractions without injected spectra. Crosses at zero indicate that none of the searches recovered the correct period.}
\label{fig:rvsinj}
\end{figure}

We tested five evolutionary examples with $M_1=0.477$\,\msun{} and $M_2=4.30$\,\msun{}. The inner mass ratios span 0.825--1 and the inner periods span 1.99--3.26 days. Together the stars contribute 3.93--4.33\% of the continuum near 860 nm. For each of 128 sets of initial conditions, we used the same 2,048 noise realizations. In the search with no upper limit on the fitted light fraction, 19--22 of the 2,048 trials exceeded the global 1\% threshold at any period, compared with 21 without an injected signal. In no case did the strongest peak above the threshold recover the injected period (\cfref{fig:rvsinj}). The strongest peak in the observed spectra, at 1.588 days, requires more than 100\% of the observed continuum. We therefore cannot exclude any of the five stellar pairs.


\textit{Crowding.} The two nearest Gaia sources lie $4\farcs99$ and $5\farcs82$ away and have $G=20.65$ and 17.60, respectively. Allowing the photocenter to shift relative to a fixed contaminant as the giant varies decreases $-2\ln{\cal L}$ by 1.97. Adding the orbit still decreases it by 112.83. Closer blends and infrared contamination remain possible. The cutouts in Appendix~\ref{app:field} show how crowding and diffuse emission vary across the survey images.

Table~\ref{tab:alternatives} summarizes the alternatives and the observations that constrain each model.
\begin{table}[!htbp]
\caption{Constraints on the nature of the companion and the origin of the variability}\label{tab:alternatives}
\centering\footnotesize
\setlength{\tabcolsep}{3pt}
\renewcommand{\arraystretch}{1.16}
\begin{tabular}{@{}lll@{}}
\toprule
\parbox[t]{.24\linewidth}{\raggedright Hypothesis\strut} & \parbox[t]{.51\linewidth}{\raggedright Observational or physical constraint\strut} & \parbox[t]{.20\linewidth}{\raggedright Assessment\strut} \\
\midrule
\parbox[t]{.24\linewidth}{\raggedright Single black hole\strut} & \parbox[t]{.51\linewidth}{\raggedright A dark companion reproduces the RVs, astrometry, and photometry. Several objects could share the inferred mass.\strut} & \parbox[t]{.20\linewidth}{\raggedright Viable\strut} \\
\parbox[t]{.24\linewidth}{\raggedright Single main-sequence B star\strut} & \parbox[t]{.51\linewidth}{\raggedright The predicted blue flux and irradiation are generally too large. The blue calibration affects the comparison for stars rotating near breakup.\strut} & \parbox[t]{.20\linewidth}{\raggedright Disfavored\strut} \\
\parbox[t]{.24\linewidth}{\raggedright Be star with a disk\strut} & \parbox[t]{.51\linewidth}{\raggedright Smooth, warm disks reradiate much of the intercepted light. We lack resolved Balmer line profiles.\strut} & \parbox[t]{.20\linewidth}{\raggedright Smooth disk models disfavored\strut} \\
\parbox[t]{.24\linewidth}{\raggedright Inflated or chemically peculiar accretor\strut} & \parbox[t]{.51\linewidth}{\raggedright Cool, luminous accretors produce detectable lines. Hotter stars have spectra that depend on their mass-transfer histories.\strut} & \parbox[t]{.20\linewidth}{\raggedright Some models remain viable\strut} \\
\parbox[t]{.24\linewidth}{\raggedright Obscured star\strut} & \parbox[t]{.51\linewidth}{\raggedright Infrared limits disfavor a warm shell. A narrow screen could intercept less light.\strut} & \parbox[t]{.20\linewidth}{\raggedright Depends on geometry\strut} \\
\parbox[t]{.24\linewidth}{\raggedright Pair of main-sequence stars\strut} & \parbox[t]{.51\linewidth}{\raggedright Both equal- and unequal-mass pairs fit the data. The lines of two rapid rotators can escape detection.\strut} & \parbox[t]{.20\linewidth}{\raggedright Viable\strut} \\
\parbox[t]{.24\linewidth}{\raggedright Star with a neutron star or white dwarf\strut} & \parbox[t]{.51\linewidth}{\raggedright The remnant mass sets the required mass of the luminous star. A model with a $1.4$\,\msun{} remnant fits the observations.\strut} & \parbox[t]{.20\linewidth}{\raggedright Viable\strut} \\
\parbox[t]{.24\linewidth}{\raggedright Single neutron star\strut} & \parbox[t]{.51\linewidth}{\raggedright A maximum mass of $2.35$\,\msun{} is difficult to reconcile with the RVs alone. Astrometry strengthens this constraint.\strut} & \parbox[t]{.20\linewidth}{\raggedright Disfavored at this mass limit\strut} \\
\parbox[t]{.24\linewidth}{\raggedright Two ordinary neutron stars or white dwarfs\strut} & \parbox[t]{.51\linewidth}{\raggedright A combined mass below $2.8$\,\msun{} is difficult to reconcile with the RVs even for a very low mass giant.\strut} & \parbox[t]{.20\linewidth}{\raggedright Disfavored\strut} \\
\parbox[t]{.24\linewidth}{\raggedright More massive remnant systems\strut} & \parbox[t]{.51\linewidth}{\raggedright Two heavy neutron stars, a massive neutron star and a white dwarf, or a higher-order multiple could supply the mass. Their formation rates are uncertain.\strut} & \parbox[t]{.20\linewidth}{\raggedright Unresolved\strut} \\
\parbox[t]{.24\linewidth}{\raggedright Spots or pulsations\strut} & \parbox[t]{.51\linewidth}{\raggedright The brightness maxima track the RV extrema. Activity superposed on tidal variations would change the inferred masses.\strut} & \parbox[t]{.20\linewidth}{\raggedright Mixed models viable\strut} \\
\parbox[t]{.24\linewidth}{\raggedright Gaia scanning law or a fixed blend\strut} & \parbox[t]{.51\linewidth}{\raggedright The RVs and the ground-based light curve independently recover the orbital period or its first harmonic.\strut} & \parbox[t]{.20\linewidth}{\raggedright Disfavored as the sole cause\strut} \\
\bottomrule
\end{tabular}
\end{table}

\section{Origin of the Photometric Variability}\label{app:phot}

\textit{Period and phase stability.} We fit a common period and three harmonics per band to 130 Gaia $G$, 120 $G_{\rm RP}$, 114 $G_{\rm BP}$, and 198 OGLE $I$ measurements, allowing for correlated noise and outliers. The strongest peak in each band corresponds to a period between 31.656 and 31.662 days. Omitting one season at a time gives orbital periods of 63.3127--63.3235 days. Using only the first 250 measurements, we predicted the time of minimum light in the later data to within one day. The frequency of the observed signal lies above the upper limit of the Gaia long-period variable search. Imposing that limit reproduces the catalog peak near 47 days.

\cfref{fig:phase} uses the strongest photometric period for each series. Its survey masks and six-hour TESS bins differ from those used to infer the common orbital clock. We independently recover periods of 31.69 and 31.78 days in ASAS-SN $g$ and $V$, respectively \citep{Shappee2014ASASSN,Kochanek2017ASASSN}. After fitting an offset for each filter, we obtain 31.66 days from 33 SkyMapper measurements \citep{Onken2024SkyMapper}.

The variability is weaker in the infrared. Two reductions of the same WISE images give $W1$ semiamplitudes of $2.10\pm0.18$\% and $1.87\pm0.44$\%. We also measured the flux in the wings of the stellar profile in 120 VVV images. Of 462 SPHEREx images, 384 passed our cuts. The correlation between wavelength and orbital phase in the SPHEREx observations makes it difficult to separate spectral features from variability.

\textit{Eclipses and shorter periods.} In eight TESS sectors, the system contributes only 48--58\% of the light in a 1.2-pixel aperture \citep{Ricker2015TESS}. We localized the double wave to within $2''$ of the target, but its amplitude depends on the background and pointing corrections. We therefore used only the Gaia and OGLE light curves to fit the tidal model. In a search over 89 eclipse templates, 39\% of our correlated-noise simulations produced a stronger apparent eclipse than we observed. We cannot rule out grazing eclipses. In one example, increasing $i$ from $100^\circ$ to $100.5^\circ$ reduced the recovery rate from 99.9\% to 27\%.

At the previously reported period of 3.898 days \citep{Wang2025Flares}, the TESS amplitude decreases from 2.72 parts per thousand (ppt) in sector 38 to 0.82 ppt in the remaining sectors. A 4.93-day peak shifts to 4.03 days when we change the background correction. Using GYRE \citep{Townsend2013,Townsend2018}, we find fundamental radial pulsation periods of 6.8--7.6 days for two models of the giant. Nonradial pulsations remain possible. We find no sufficiently stable pulsation to measure the light-travel time across the orbit. Starspots can reproduce the shape of the folded light curve \citep{Nagarajan2023Ell}, but would have to maintain the observed phase relation to the RVs over 11 years.

\begin{figure}[htbp]
\centering
\includegraphics[width=.83\linewidth]{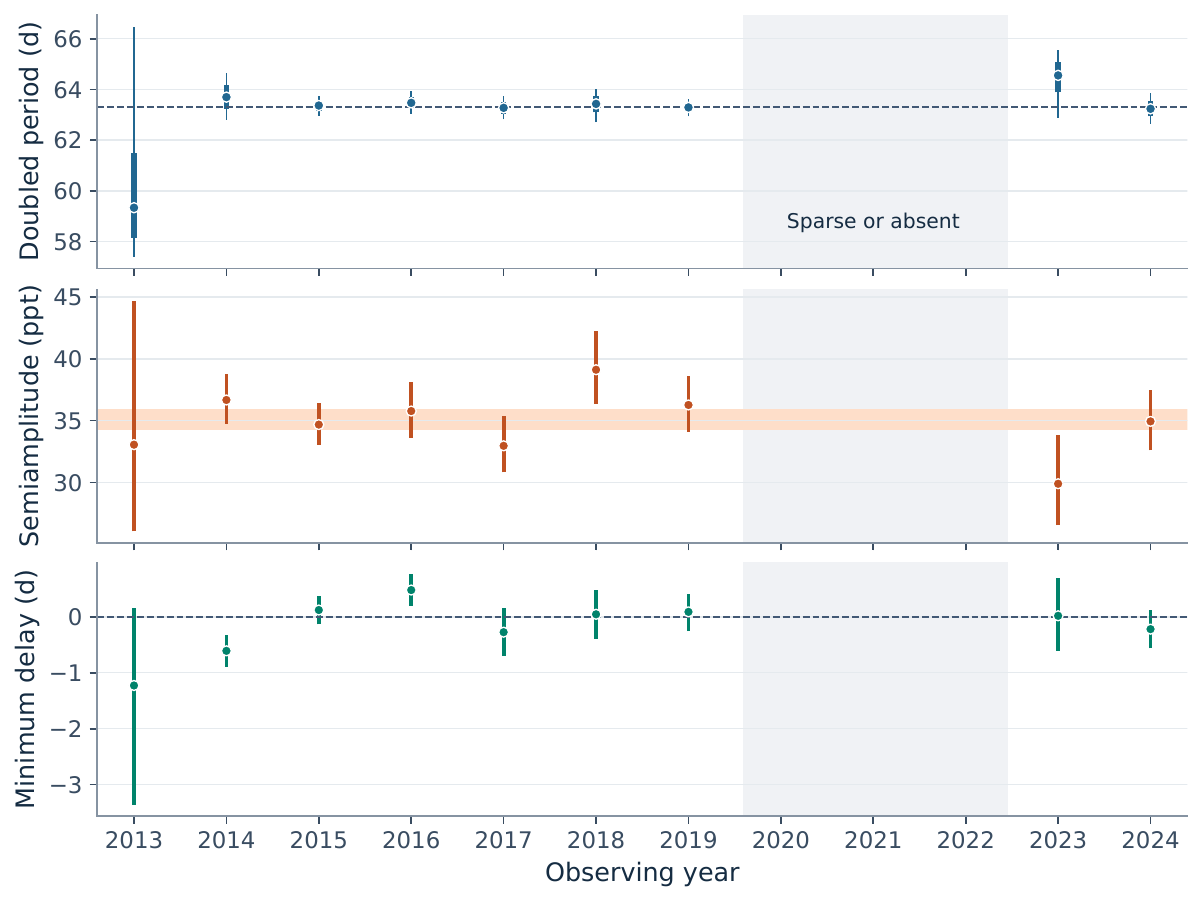}
\caption{\textbf{Seasonal variability in Gaia $G$ and OGLE $I$.} From top to bottom, we show twice the measured photometric period (68\% and 95\% intervals), the semiamplitude, and the time of minimum light relative to the common ephemeris (68\% intervals). Dashed lines indicate the common ephemeris and the orange band spans the reference amplitudes. The 2013 observations cover only 38\% of a cycle at twice the orbital frequency.}
\label{fig:seasonal}
\end{figure}

\textit{Seasonal variations.} The common period falls within the 95\% profile intervals of all nine usable seasons (\cfref{fig:seasonal}). Allowing a separate mean flux for each year gives $P=63.3182\pm0.0057$ days. A quadratic fit gives $\dot{P}=(-1.27\pm1.18)\times10^{-5}$ days per day. The annual offsets change the fitted $I/G$ amplitude ratio from 1.044 to 0.986, so we attach little significance to the small difference between these bands. The modulation persists in 479 ASAS-SN $g$ measurements binned by camera and night after the last OGLE season. Grouping the noise over 28 days, we measure a cosine coefficient of $-39.7\pm5.7$ ppt at twice the orbital frequency.

\textit{Rotation and starspots.} We independently modeled the distorted surface using the angular radius inferred from $K_{\rm s}$. For synchronous rotation, we obtain $M_2=4.55$ [3.97, 5.18]\,\msun{}. Rotation frequencies of 0.5 and 2 times the orbital frequency give median companion masses of 4.52 and 4.67\,\msun{}, respectively. If spots contribute half the observed modulation in phase with the tidal signal, the median increases to 5.19\,\msun{}. A contribution of 30\% in the opposite phase decreases it to 4.37\,\msun{}. Each calculation uses the same observations.

\textit{Phase offsets and orbital harmonics.} We used the archived $t_4$ photometric fit with the color and flux cuts of the reference analysis. Its four-band likelihood includes a shared Mat\'ern-$3/2$ process and independent Student errors. To estimate the measured photometric extrema, we matched its posterior draws to astrometry-plus-RV draws within 0.0015 days in period. Each photometric draw was weighted by the number of matching orbital draws, and the orbit was sampled within the matching interval. The period constraint is shared. The harmonic coefficients and RV phases are fitted separately, and the phase differences propagate uncertainties in both. Maximum and minimum RV are evaluated at the extrema of the eccentric Keplerian. We locate each brightness extremum in its own quarter of the orbit using the full three-harmonic fit.

For the residual check, we use 2,400 stored predictions from the reference dark-companion fit. For each draw we condition the compressed photometric covariance on the joint period and compare the measured and predicted $G$ and $I$ coefficients. Replicates use the same conditional covariance. We also evaluate the differences between the two maxima and between the two minima in each band, together with the two corresponding $I-G$ contrasts. The family statistic is the largest absolute residual among the six contrasts, scaled by their predictive standard deviations. These checks measure agreement with the fitted light-curve model over the variations probed by the first three harmonics.

\begin{table}[htbp]
\centering
\caption{Harmonics of the full orbital modulation}\label{tab:tideharm}
\footnotesize
\begin{tabular}{@{}lcllll@{}}
\toprule
Band & $k$ & Measured $A_k$ (ppt) & Measured $\phi_k$ & Tidal $A_k$ (ppt) & Tidal $\phi_k$ \\
\midrule
$G$ & 1 & 2.20 [0.66, 4.12] & $-0.075$ [$-0.350$, $+0.130$] & 1.46 [1.13, 1.85] & $-0.120$ [$-0.158$, $-0.088$] \\
$G$ & 2 & 34.49 [32.49, 36.47] & $+0.253$ [$+0.247$, $+0.258$] & 35.87 [34.60, 37.14] & $+0.250$ [$+0.247$, $+0.252$] \\
$G$ & 3 & 3.29 [1.33, 5.36] & $-0.060$ [$-0.100$, $-0.014$] & 2.16 [1.39, 3.46] & $-0.011$ [$-0.040$, $+0.009$] \\
$I$ & 1 & 2.59 [1.16, 4.10] & $-0.155$ [$-0.267$, $-0.046$] & 1.34 [1.05, 1.71] & $-0.124$ [$-0.163$, $-0.092$] \\
$I$ & 2 & 35.78 [34.24, 37.29] & $+0.249$ [$+0.245$, $+0.252$] & 34.54 [33.34, 35.76] & $+0.250$ [$+0.247$, $+0.252$] \\
$I$ & 3 & 2.06 [0.77, 3.42] & $+0.009$ [$-0.042$, $+0.060$] & 1.93 [1.18, 3.19] & $-0.012$ [$-0.043$, $+0.010$] \\
\bottomrule
\end{tabular}
\par\smallskip
\begin{minipage}{.98\linewidth}\footnotesize
Each term in the relative flux is $A_k\cos[2\pi k(\phi-\phi_k)]$, with $A_k$ in parts per thousand. We give a representative bright phase $\phi_k$ modulo $1/k$ and central 90\% intervals unwrapped about the circular mean. Phases refer to the common epoch of \cfref{fig:tidephase}. The measured column uses free harmonic coefficients and the shared timing constraint. The tidal predictions come from the joint dark-companion posterior. All summaries share photometry.
\end{minipage}
\end{table}

\section{Comparison of Companion Models}\label{app:models}

\begin{figure}[htbp]
\centering
\includegraphics[width=.965\linewidth]{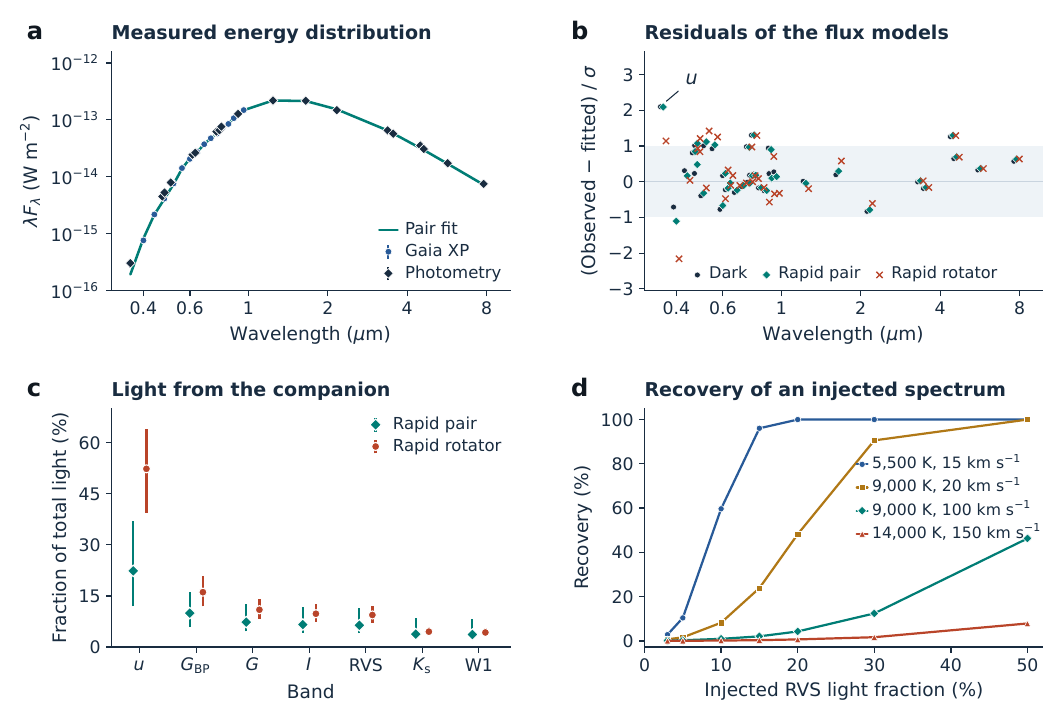}
\caption{\textbf{Companion light and the sensitivity of the spectral search.}
\textbf{(a)} Observed fluxes and model predictions for a giant orbiting two rapid rotators. The line connects median predictions in selected bands.
\textbf{(b)} Residuals for three companion models. Shading and error bars indicate marginal $1\sigma$ uncertainties.
\textbf{(c)} Fraction of the total light contributed by one or two rapid rotators. Bars enclose 90\% of the posterior samples.
\textbf{(d)} Recovery of a single injected stellar spectrum with $\log g=4$ and $K_2=13$\,\kms{}. We used 16,000 trials and a global 1\% false-alarm threshold over 145 templates. The test for a pair also includes the inner orbital motion (\cfref{fig:rvsinj}).}
\label{fig:light}
\end{figure}

\textit{Fluxes and irradiation.} We fit 15 bins of Gaia spectrophotometry (XP) with their covariance and 19 broadband fluxes extending to $8\,\mu$m (\cfref{fig:light}). We accounted for calibration offsets shared by measurements from the same survey, uncertain orbital phases, and smooth errors in the predicted spectra. We adopted the extinction law of \citet{Fitzpatrick2019} with a local correction derived from 139 nearby stars \citep{Green2025} and tested an alternative law \citep{Gordon2023Extinction}. All components share the same distance and foreground extinction.

We computed ATLAS12 atmospheres \citep{Kurucz2014} for the giant. In our reference model we adopted a surface hydrogen mass fraction of 0.19. At fixed iron mass fraction, this increases [Fe/H] by 0.566 dex. The fitted [Fe/H] of $+0.22$ [$+0.03,+0.53$] therefore depends on the assumed surface composition. We also tested atmospheres with normal and intermediate hydrogen abundances.

To calculate the light curve, we integrated the specific intensity over the visible surface of the giant at each orbital phase. We included rotation, limb and gravity darkening, Doppler beaming, irradiation, and dilution by the companion. We allowed the rotation period $P_{\rm rot}$ to differ from the orbital period. We used the masses and separation to calculate the equivalent radius of the giant's Roche lobe for a circular orbit \citep{Eggleton1983Roche}. The giant fills about 72\% of this radius. With the same physical assumptions, the first three harmonics of our light curves outside eclipse agree with PHOEBE to within 0.25 ppt \citep{Prsa2016PHOEBE,Conroy2020PHOEBE}.

For moderately and rapidly rotating companions, we used MIST and Geneva evolutionary tracks, respectively \citep{Choi2016MIST,Georgy2013}. For an oblate star, we computed the flux directed toward the observer and toward the giant separately \citep{EspinosaLaraRieutord2011GravityDarkening}. We also considered a star rotating at 99.9\% of its critical angular velocity and viewed equator-on. In the model with two rapid rotators, the pair contributes 22.4 [12.0, 37.1]\% of the total flux in $u$ but only 6.4 [4.1, 11.5]\% in the RVS band. This difference motivates our proposed blue spectroscopy.

\textit{Joint likelihood.} For each trial orbit and giant mass, Equation~(\ref{eq:mass}) gives $M_2$. The same companion flux that shifts the photocenter dilutes the variability. We fit the astrometry, RVs, mean fluxes, and light curves together, retaining the covariance between the period and the 24 harmonic coefficients. In a separate fit, we replaced the RVs with the individual spectral pixels. Using both in the same likelihood would count the spectra twice.

We define $C=-2\ln{\cal L}$. The minimum $C$ increases by 0.416 when we replace the dark companion with a pair of rapid rotators. For each alternative the ratio of the maximum likelihoods is $\exp(\Delta C/2)$, where $\Delta C=C_{\rm alternative}-C_{\rm dark}$ at the respective best fits. To account for the range of parameters that fit the data, we also calculate the Bayesian evidence $Z=\int {\cal L}(\theta)\pi(\theta)\,d\theta$ for each model (Table~\ref{tab:compare}). We used four independent ensembles of Markov chains and estimated each integral using bridge sampling \citep{terBraak2006,Meng1996,Gronau2017}.

We adopted uniform priors on $P$ between 62 and 65 days, $\cos i$ between $-0.65$ and 0.65, and $e$ between 0 and 0.2. For the mass and radius of the giant, we adopted log-uniform priors spanning 0.2--4.5\,\msun{} and 10--34\,\rsun{}, respectively. 
\begin{table}[!t]
\caption{Comparison of luminous companions with a dark companion}\label{tab:compare}
\centering
\footnotesize
\setlength{\tabcolsep}{1.8pt}
\begin{tabular*}{\linewidth}{@{\extracolsep\fill}lrrrrrrrrrr@{}}
\toprule
Alternative & $M_2$ & $\beta_G$ & $L_2$ & $H$ & $\Delta C$ & RV & Pixel & Noise & Iron & Width \\
\midrule
Rapid pair & 4.57 & 7.3 & 65 & 0.32 & 0.42 & 1.65 & 1.52 & 1.48 & 0.80 & 1.38 \\
Equal pair & 4.56 & 7.5 & 67 & 0.28 & 0.68 & 2.26 & 2.02 & 1.93 & 1.01 & 1.86 \\
Unequal pair & 4.58 & 7.4 & 82 & 0.24 & 0.65 & 3.07 & 2.78 & 2.38 & 1.29 & 2.59 \\
Star + remnant & 4.49 & 6.9 & 103 & 0.20 & 0.75 & 5.89 & 4.93 & 4.47 & 2.33 & 4.54 \\
Main sequence & 4.32 & 11.2 & 332 & 0.07 & 6.33 & 1044 & 808 & 1036 & 319 & 657 \\
Rapid rotator & 4.36 & 11.0 & 315 & 0.09 & 5.85 & 580 & 458 & 564 & 180 & 375 \\
Near-critical & 4.44 & 9.5 & 370 & 0.09 & 3.59 & 134 & 107 & 109 & 43.0 & 94.2 \\
\bottomrule
\end{tabular*}
\par\vspace{3pt}
\begin{minipage}{\linewidth}
\footnotesize
We give the median total companion mass (\msun{}), $G$-band light fraction (\%), luminosity (\lsun{}), and fraction $H$ of incident light reradiated locally. $\Delta C$ is the minimum $C$ for each model minus that for the dark companion. The last five columns give $Z_{\rm dark}/Z_{\rm alternative}$ using the reference RVs, spectral pixels in place of RVs, additional covariance, a prior on the initial iron abundance, or a different line-width calibration, respectively. The equal and unequal pairs have moderate rotation and mass ratios of 1 and 0.65, respectively. The remnant mass is $1.4$\,\msun{}.
\end{minipage}
\end{table}

\textit{Mass estimates.} Of 120,000 samples per model, 84.51\% of the dark companion masses and 87.68\% of the combined masses of two rapid rotators fall between 2.5 and 5\,\msun{}. These fractions describe mass ranges conditional on the model. They do not give the probability that the system contains a black hole.

\textit{Numerical uncertainty and prior sensitivity.} We obtain $\ln(Z_{\rm dark}/Z_{\rm pair})=0.501$ with a Monte Carlo standard error of approximately 0.005 estimated from blocks of samples. A separate integration with a fixed overlap function gives an evidence ratio of 1.649, while longer chains give 1.662. These differences reflect sampling uncertainty alone.

The reference calculation assigns zero likelihood to companion masses outside the model grid. Only 0.59264 of the joint prior on the orbital parameters and giant mass yields a companion mass within the pair grid (3.4--10\,\msun{}). Renormalizing the pair prior alone over this interval changes the evidence ratio from 1.650 to $1.650\times0.59264=0.978$. Neither calculation includes the relative formation rates of the two systems.

\textit{Calibration.} The bluest Gaia bin and VPHAS+ $u$ measurement strongly affect the inferred companion light. Integrating the red part of the observed spectrum through the median OmegaCAM response gives a red leak equivalent to 13.9\% of the measured $u$ flux. The response varies across the detector, and the survey calibration is uncertain. We repeated the calculation with the measured filter and detector responses and atmospheric transmission. We also narrowed the first XP bin from 380--420 to 400--420 nm, recomputing the flux, response, and covariance together.

For each stellar model sample, we integrated over the longitude of the ascending node and the extra astrometric scatter. Table~\ref{tab:cal} shows the effect of changing the photometric and astrometric reductions together. Within each row we use the same data for all hypotheses. The changes in the evidence ratios exceed the numerical uncertainties and can reverse the preference between a dark companion and a pair. We therefore report the results for each reduction.

\begin{table}[htbp]
\caption{Sensitivity of the companion mass and evidence ratios to calibration}\label{tab:cal}
\centering\footnotesize
\begin{tabular}{@{}llrrrrr@{}}
\toprule
Astrometry & Fluxes & $M_{2,\rm dark}$ & $M_{2,\rm pair}$ & Pair & Critical & Rapid single \\
\midrule
Adopted & Original & 4.63 & 4.57 & 1.65 & 134 & 580 \\
Adopted & ESO, 380 nm & 4.62 & 4.56 & 1.59 (0.002) & 252 (0.003) & 1076 (0.003) \\
Adopted & ESO, 400 nm & 4.61 & 4.69 & 0.73 (0.019) & 11.8 (0.055) & 35.1 (0.017) \\
Default & Original & 4.62 & 4.57 & 0.918 (0.002) & 57.3 (0.003) & 202 (0.004) \\
Default & ESO, 400 nm & 4.60 & 4.71 & 0.4 (0.016) & 4.73 (0.068) & 11.5 (0.027) \\
No field term & Original & 4.52 & 4.43 & 2.42 (0.017) & 172 (0.021) & 662 (0.019) \\
\bottomrule
\end{tabular}
\par\smallskip
\begin{minipage}{.94\linewidth}\footnotesize
We give median masses in \msun{} for a subset of 20,160 samples per model. Using this subset changes the reference median for the dark companion from 4.624 to 4.628\,\msun{}. The last three columns give $Z_{\rm dark}/Z_{\rm alternative}$. Default uses the public Gaia averaging procedure with the same field correction. ESO indicates that we replaced the four VPHAS+ response curves. The wavelength gives the lower edge of the first XP bin. Parentheses give approximate sampling errors on the change in the natural logarithm of the ratio. The reference calculation has a separate integration uncertainty.
\end{minipage}
\end{table}

\section{Circumstellar Extinction and Disk Emission}\label{app:disk}

A rapidly rotating B star could host a decretion disk \citep{Rivinius2013BeReview}. We varied the disk density, radius, inclination, and optical depth \citep{Vieira2015IRExcess,Vieira2017BeDiscs}. In the older of two $4.6$\,\msun{} models, the disk can reduce the direct stellar flux in $G$ to 22\% of its unobscured value. Once we include emission from the disk, at least 87\% of the original flux remains. This calculation applies to smooth, warm disks. We lack the resolved Balmer and helium line profiles needed to classify a Be star.

For a moderately rotating star halfway through its main-sequence lifetime, one magnitude of additional extinction reduces its contribution in $G$ from 18.3\% to 11.0\%. A spherical absorber would intercept approximately 387\,\lsun{}. Even conservative upper limits extending through the Herschel bands allow only about 38\,\lsun{} of unresolved blackbody emission at 30--1,500 K. At $24\,\mu$m, fitting the local background gives a flux density of 2.25--2.35 mJy with a scatter of 0.49 mJy, consistent with the photospheric prediction of 2.2 mJy \citep{Carey2009MIPSGAL}. A narrow screen could intercept less light. Cold, patchy, or extended material left over from mass transfer remains possible, although a screen outside the orbit would have to obscure one component preferentially as the stars move.

\section{Mass Transfer and the Survival of a Stellar Pair}\label{app:evol}

We evolved a $3.17$\,\msun{} donor and a $3.90$\,\msun{} point mass in a 3.20-day orbit with MESA \citep{Jermyn2023}. At an age of 312 Myr, the orbital period reaches 63.316 days. The donor has a mass of $0.465$\,\msun{}, a radius of $20.35$\,\rsun{}, and an effective temperature of 6050 K. The accretor has a mass of $4.43$\,\msun{}. This model reproduces the observed period and approximately matches the inferred radius and temperature. Its donor mass falls below the 90\% interval from the tidal fit. In four sequences that bracket the observed period, the donor spends approximately 31,000 years heating from 5800 to 6500 K.

For a hierarchical triple, we followed the growth and rotation of the two inner stars as the outer orbit evolved through mass transfer. We checked for Roche-lobe overflow and dynamical instability throughout the evolution \citep{Eggleton1983Roche,Mardling2001Tides,Vynatheya2022}. In selected calculations neglecting tides in the inner binary, the final inner periods span 0.82--5.40 days and the separations span 6.1--21.1\,\rsun{}. The shortest-period binaries are generally easier to detect photometrically. Longer-period pairs have less room to remain dynamically stable.

At 80 stages along the evolutionary tracks, we held the masses and radii fixed and integrated the motion of all three stars with REBOUND \citep{Rein2012REBOUND,Rein2015WH,Rein2015IAS}. Of 1,280 trials, 1,207 passed the contact, orbital, and numerical checks over 1,024 outer periods. Of 108 longer integrations, 99 passed over 16,384 outer periods. These tests at discrete stages cannot establish continuous stability during mass transfer.

When we include radiative tides, we find surviving prograde and retrograde examples with inner periods of 1.99 and 3.18 days, respectively. Their companion temperatures are 9837 and 9322 K, and the two stars in each system contribute 4.9\% and 5.1\% of the total $G$-band flux, respectively. Including this light changes the minimum $C$ by $-0.33$ and $-0.25$ relative to the same evolutionary histories with the companion light set to zero.

\textit{Perturbations to the giant's orbit.} Following \citet{Nagarajan2024ESPRESSO}, we sampled the three-body integrations at the observed epochs and refit a Keplerian orbit. For coplanar pairs with periods of 1.99, 2.29, and 3.18 days, the median rms RV residuals over 16 initial phases are 41, 49, and 78 m\,s$^{-1}$, respectively. The corresponding along-scan residuals are 0.031, 0.038, and 0.060 $\mu$as. The predicted shifts in the times of photometric minima are less than one minute. These perturbations are too small to detect in the available data. None of these configurations requires eclipses of the inner pair.

\textit{Formation.} Three coplanar pairs remain detached throughout the prescribed mass and angular momentum histories. Direct capture of a pressureless stream generally fails to supply both the stellar spin and orbital torque. Some prograde examples satisfy the integrated constraints if gas redistributes angular momentum during mass transfer. The mechanism remains uncertain. Including synchronous donor rotation changes the predicted outer period by 2.69 days in one example. The formation rate of these systems remains unknown.

\section{Compact Remnants and Accretion}\label{app:remnant}

We simulated observations at the maximum allowed neutron star mass. For a limit of $2.35$\,\msun{} and $M_1$ approaching zero, 81 of 16,384 RV simulations gave a likelihood penalty at least as large as observed. Including the astrometry for a dark companion reduced this number to two. At $2.60$\,\msun{} we found 15 of 8,192 trials. The physical limit depends on spin and the equation of state \citep{Romani2022J0952,Margalit2017MaxMass}.

For $M_1\geq0.30$\,\msun{} and a combined remnant mass of at most $2.80$\,\msun{}, only one of 16,384 trials exceeded the observed penalty. This disfavors two ordinary neutron stars or two white dwarfs. At a combined mass limit of $3.75$\,\msun{}, we found 1,569 exceedances in 8,192 trials. A massive neutron star with a white dwarf, two heavy neutron stars, or a higher-order multiple remains possible. Forming two heavy neutron stars requires substantial accretion or unusually large birth masses and survival through two stellar collapses. The birth masses and velocity impulses are uncertain.

We measured $-48\,\mu$Jy at 1.284 GHz with a local scatter of $71\,\mu$Jy in the MeerKAT map \citep{Goedhart2024SMGPS}. Three Swift visits yielded one photon within $28.3''$ against 0.19 expected. The eROSITA limit depends on absorption and spectral shape. Weak accretion onto either remnant remains possible.

\section{Survey Selection and Previous Black Hole Candidates}\label{app:select}

Of 5,938,714 Gaia DR4 solution records, 97,794 solutions for 96,455 sources passed the $0.3$\,\msun{} mass function cut. The first five subsets contained 89,880 sources. We searched 89,280, detected orbital signals in 70,999, and selected 3,279 candidates. The remaining 6,575 sources have no final rankings.

Of the 26 sources graded A+, 24 appear in Gaia's highest confidence class and one is the rejected candidate Gaia-BHOI-068. Our target had the smallest improvement in BIC. Agreement with the RVs allowed it to qualify despite $\Delta{\rm BIC}<100$. Combining the fifth percentile of the astrometric mass function ($1.786$\,\msun{}) with the lower catalog mass of the giant ($0.900$\,\msun{}) gave $3.013$\,\msun{} for the companion. Substituting $0.68$ or $0.65$\,\msun{} for that lower input gives 2.77 or 2.74\,\msun{}, respectively. The grade is a selection criterion and carries no weight in the physical fit.

The official spectroscopic search used a different estimate of the giant mass. The catalog gives $K_1/\sigma_K=30.94$, 43 RVs, and $G_{\rm RVS}=12.35$, passing the respective official cuts of 20, 20, and 13.5. At $M_1=5.011$\,\msun{}, the lower estimate of the minimum companion mass ($7.817$\,\msun{}) exceeds $5$\,\msun{}, and its uncertainty-adjusted mass bound of $5.543\,\msun{}$ exceeds the primary estimate plus three times its upward uncertainty ($5.140\,\msun{}$). The mass ratio of 1.56 fails the third cut of 2. For a stripped giant the ratio is higher, but the minimum mass generally falls below $5$\,\msun{}. Gaia published no astrometric orbit for this source.

Our target is absent from all 126 entries in the DR4 black hole catalog \citep{Gaia2026BH}. We found no earlier black hole claim in the literature we examined.

In LB-1, HR~6819, the Unicorn, and the Giraffe, line blending or underestimated companion light affected the original mass estimates \citep{Shenar2020LB1,ElBadryQuataert2021BeStripped,ElBadry2022StrippedGiants}. In NGC~1850 BH1 the adopted mass of the visible star was particularly important \citep{ElBadryBurdge2022NGC1850}. Ultraviolet spectroscopy revealed a hot companion in MWC~656 \citep{MullerHorn2026MWC656}. The substantial foreground extinction toward \gstar{} limits the sensitivity of a similar experiment.

\section{Follow-up Spectroscopy}\label{app:observe}

We recommend obtaining at least two independent spectra near each RV extremum of the giant, at approximately $-115$ and $+39$\,\kms{}. Observations separated by a few hours and on consecutive nights would sample the motion of a possible inner pair. For VLT/UVES at a resolving power of 40,000, we estimate that a 1,800 s exposure with the 390+580 setting at an airmass of 1.2 would give signal-to-noise ratios per resolution element of 35, 105, and 131 near H$\beta$, He~I 5876, and H$\alpha$, respectively. The 437+860 setting would add Mg~II 4481, the oxygen triplet, parts of the Ca~II triplet, and Paschen lines.

We simulated 24 UVES visits over 196 days at 32 initial phases and calibrated a global 1\% threshold using 131,072 noise realizations. For the 1.99-, 2.29-, and 3.18-day pairs, the strongest peak exceeded this threshold at the correct line-splitting frequency in 14\%, 83\%, and 2\% of trials, respectively. Choosing dates to reduce aliases gave 25\% and 3\% recovery for the 1.99- and 3.18-day pairs on withheld phases. Including comparison-star residuals gave 6\% and less than 1\% over all phases. Even without detecting secondary lines, independent RVs would test the mass function.

\FloatBarrier
\clearpage

\bibliography{references}{}
\bibliographystyle{aasjournalv7}
\end{document}